\documentclass[
aps,
preprint,
superscriptaddress,
nofootinbib,
floatfix
]{revtex4-2}
\usepackage[utf8]{inputenc}
\renewcommand\thesubsubsection{\Alph{subsubsection}}
\usepackage[title]{appendix}
\usepackage[colorlinks,
linkcolor=blue,
filecolor=blue,
anchorcolor=blue,
urlcolor=blue,
citecolor=blue,
bookmarks=false,
]{hyperref}
\usepackage{graphicx}
\usepackage{subfigure}
\usepackage{amssymb}
\usepackage{amsmath}
\usepackage{bm}
\usepackage{dsfont}
\usepackage{booktabs}
\usepackage{xcolor}
\usepackage{placeins}
\usepackage{needspace}
\allowdisplaybreaks[4]
\usepackage{mathrsfs}

\allowdisplaybreaks[4]

\begin{document}
\title{\bf \boldmath Axion-meson mixing and axion-photon coupling at NNLO in large-$N_C$ chiral perturbation theory}

\author{Xin-Qiang Li}
\email{xqli@mail.ccnu.edu.cn}
\affiliation{
	Institute of Particle Physics and Key Laboratory of Quark and Lepton Physics (MOE),
	Central China Normal University,
	Wuhan, Hubei 430079, China
}
\author{Ya-Dong Yang}
\email{yangyd@mail.ccnu.edu.cn}
\affiliation{
	Institute of Particle Physics and Key Laboratory of Quark and Lepton Physics (MOE),
	Central China Normal University,
	Wuhan, Hubei 430079, China
}
\affiliation{
	Institute of Particle and Nuclear Physics,
	Henan Normal University,
	Xinxiang, Henan 453007, China
}
\author{Yuan-He Zou}
\email{yuanhe99zou@mails.ccnu.edu.cn}
\affiliation{
	Institute of Particle Physics and Key Laboratory of Quark and Lepton Physics (MOE),
	Central China Normal University,
	Wuhan, Hubei 430079, China
}

%\date{\today}

\begin{abstract}
We study axion-meson mixing and axion-photon coupling in $U(3)$ chiral perturbation theory (ChPT) up to next-to-next-to-leading order (NNLO) in a simultaneous expansion in powers of external momenta, quark masses and $1/N_C$, including first-order strong isospin breaking. The even-parity low-energy constants (LECs) involved are constrained by a joint fit to lattice-QCD and phenomenological inputs for pseudoscalar masses, decay constants and $\eta-\eta^\prime$ mixing observables. Using the NNLO field transformation, we fit six odd-intrinsic-parity
parameters to the singly virtual transition form factors and two-photon decay widths of $\pi^0$, $\eta$ and $\eta^\prime$, with naturalness priors based on naive dimensional analysis in $U(3)$ ChPT. The resulting NNLO amplitudes, including one-loop corrections, also determine the QCD-induced axion-photon coupling $g_{a\gamma\gamma}^{\mathrm{QCD}}=\alpha_{\mathrm{em}} C_{a\gamma}^{\mathrm{QCD}}/(2\pi f_a)$. We obtain numerically $C_{a\gamma}^{\mathrm{QCD}}=-1.9578_{-0.0138}^{+0.0138}$ and $-1.9214_{-0.0315}^{+0.0314}$ for the two $\mathcal{O}(p^6)$ coupling prescriptions (dubbed NNLO I and NNLO II), respectively. The uncertainties quoted are $\Delta\chi^2_{\mathrm{tot}}=1$ profile intervals with the even-parity inputs held fixed. The magnitudes exceed those in the separately fitted isospin-symmetric solutions by $18.9\%$ and $16.7\%$, respectively. These results are essential for testing specific axion models and interpreting current searches for axions.
\end{abstract}

\maketitle
\newpage

\section{Introduction}
\label{sec:intro}

The strong CP problem remains one of the longstanding puzzles of quantum chromodynamics (QCD). The Peccei-Quinn (PQ) mechanism provides an elegant dynamical solution by introducing a global $U(1)_{\text{PQ}}$ symmetry that is spontaneously broken and anomalous under QCD, with the associated pseudo-Nambu-Goldstone boson identified as the axion~\cite{Peccei:1977hh,Peccei:1977ur,Weinberg:1977ma,Wilczek:1977pj,Donnelly:1978ty,Peccei:2006as,Kim:2008hd,DiLuzio:2020wdo,Choi:2020rgn}. Beyond its original role in solving the strong CP problem, the QCD axion has important implications for the early Universe~\cite{Abbott:1982af,Dine:1982ah,Preskill:1982cy,Sikivie:2006ni,Kawasaki:2013ae,Marsh:2015xka}, astrophysics~\cite{Raffelt:1990yz,Raffelt:2006cw,Giannotti:2017hny,Carenza:2024ehj}, and experimental searches~\cite{Graham:2015ouw,Irastorza:2018dyq,Sikivie:2020zpn}. Among its low-energy interactions, the axion-photon coupling is particularly important. In generic PQ axion models, the low-energy axion-photon coupling receives a model-dependent contribution associated with the electromagnetic anomaly of the PQ current and a model-independent contribution generated by QCD dynamics~\cite{Georgi:1986df,GrillidiCortona:2015jxo}. The latter is induced by the anomalous axion-gluon interaction and, at low energies, is closely related to axion mixing with the light pseudoscalar mesons and their anomalous couplings to photons. A precise determination of this QCD-induced contribution is therefore important for interpreting current searches for axions and for relating constraints on the physical axion-photon coupling to the underlying PQ models.

At low energies, the nonperturbative QCD dynamics relevant to axion interactions can be systematically described within the framework of chiral perturbation theory (ChPT)~\cite{Weinberg:1978kz,Gasser:1982ap,Gasser:1984gg,Gasser:1983yg}. For reviews of ChPT, see Refs.~\cite{Pich:1995bw,Ecker:1994gg,Scherer:2002tk,Bernard:2006gx}. Conventional three-flavor ChPT is based on spontaneous breaking of the approximate $SU(3)_L\otimes SU(3)_R$ chiral symmetry of QCD and provides a systematic low-energy expansion for the interactions of the pseudoscalar Goldstone-boson octet. The singlet sector requires special treatment, since the axial $U(1)_A$ symmetry is broken by the QCD anomaly and the corresponding singlet pseudoscalar remains massive in the chiral limit. Consequently, the state $\eta^\prime$ is not included as an explicit Goldstone degree of freedom in the conventional $SU(3)$ ChPT. However, in the limit of large $N_C$, the effects of the $U(1)_A$ anomaly are suppressed such that the singlet pseudoscalar becomes a Goldstone boson in the combined chiral and large-$N_C$ limits. The pseudoscalar octet and singlet can then be treated within a unified framework, leading to the large-$N_C$ $U(3)$ ChPT~\cite{Leutwyler:1996sa,Herrera-Siklody:1996tqr,Kaiser:2000gs}. The model-independent axion-gluon interaction couples the axion to the QCD topological charge density. There are two equivalent ways to incorporate this interaction into the chiral effective theory. One may remove the $aG\widetilde G$ term by an axial rotation of the light-quark fields, which introduces axion dependence in the quark-mass matrix and derivative axial-current couplings, and shifts the electromagnetic anomalous coupling~\cite{Georgi:1986df,GrillidiCortona:2015jxo}. Alternatively, the anomalous axion-gluon interaction can be retained and matched directly onto the $U(3)$ ChPT, where the axion enters the singlet sector through $X=\log(\det U)+i a/f_a$~\cite{Kaiser:2000gs,Gao:2022xqz}. The two formulations lead to the same physical observables, although their intermediate expressions take different forms. We adopt the latter formulation throughout this work.

The low-energy properties of the axion have been studied extensively within chiral effective field theories. Within two-flavor ChPT, the axion potential, mass, and model-independent contribution to the axion-photon coupling have been determined at next-to-leading order (NLO) by combining the chiral expansion with lattice-QCD input~\cite{GrillidiCortona:2015jxo}. Axion-related observables have likewise been studied in three-flavor chiral approaches~\cite{Lu:2020rhp}. In the large-$N_C$ $U(3)$ framework, the mixing of the axion with $\pi^0$, $\eta$, and $\eta^\prime$, together with the corresponding two-photon couplings, has been derived up to NLO, with lattice-QCD information on the $\eta-\eta^\prime$ system providing important constraints on the relevant low-energy constants (LECs)~\cite{Gao:2022xqz,Gao:2024vkw}. In parallel, the purely mesonic $U(3)$ sector has been developed up to next-to-next-to-leading order (NNLO): studies of pseudoscalar masses, decay constants, and $\eta-\eta^\prime$ mixing have incorporated lattice-QCD and phenomenological inputs~\cite{Guo:2015xva,Gu:2018swy}, while the two-photon decays and transition form factors (TFFs) of $\pi^0$, $\eta$, and $\eta^\prime$ have been calculated at one-loop order through NNLO~\cite{Bickert:2020kbn}. More recently, continuum-extrapolated lattice-QCD determinations of the QCD-induced axion-photon coupling have become available, providing independent nonperturbative benchmarks for low-energy effective theory calculations~\cite{Brandt:2026wir,Lin:2026axion}. Despite these developments, the axion sector in large-$N_C$ $U(3)$ ChPT has not yet been developed to the same chiral order as for the purely mesonic sector. This mismatch is particularly relevant in the $\delta$ expansion, where the power counting is organized according to external momenta, quark masses and $1/N_C$, with $\delta\sim\mathcal{O}(p^2)\sim \mathcal{O}(m_q)\sim\mathcal{O}(1/N_C)$~\cite{Herrera-Siklody:1996tqr,Kaiser:2000gs}. Since $N_C=3$ in the physical case, higher-order effects need not be numerically small. Moreover, in such a $\delta$ counting, the first chiral-loop contributions arise at NNLO in $U(3)$ ChPT, whereas they already enter at NLO in conventional $SU(2)$ and $SU(3)$ ChPT. Consequently, a consistent NNLO determination of the model-independent axion-photon coupling requires the axion-meson mixing relations to be worked out up to the same order.

In this work, we extend the study of axion-meson mixing in large-$N_C$ $U(3)$ ChPT to NNLO, including strong isospin-breaking corrections at first order in $m_d-m_u$. We derive the NNLO axion-meson mixing relations for $\pi^0$, $\eta$, and $\eta^\prime$, and constrain the LECs in the even-intrinsic-parity sector using lattice-QCD determinations of the $\eta$ and $\eta^\prime$ masses and mixing quantities, together with lattice data for the relevant decay constants and the kaon mass as functions of the pion mass~\cite{Ottnad:2017bjt,Gregory:2011sg,Christ:2010dd,Dudek:2011tt,Bali:2021qem,RBC:2010qam,RBC:2012cbl,BMW:2010xmi}. We then apply the resulting NNLO field redefinitions in the odd-intrinsic-parity sector, where we calculate the two-photon amplitudes and singly virtual TFFs of $\pi^0$, $\eta$, and $\eta^\prime$. The corresponding LECs are constrained by fits to low-energy meson TFF data from BESIII~\cite{BESIII:2015zpz,BESIII:2026bks}, A2/MAMI~\cite{A2:2016sjm,A2:2025srw,A2:2013wad,Adlarson:2016hpp,Berghauser:2011zz}, NA62~\cite{NA62:2016zfg}, NA60~\cite{NA60:2009una,NA60:2016nad} and L3~\cite{L3:1997ocz}, together with the corresponding two-photon decay widths, supplemented by priors based on the naive dimensional analysis (NDA) in $U(3)$ ChPT. Combining the even- and odd-intrinsic-parity sectors, we determine the QCD-induced contribution to the axion-photon coupling using the obtained NNLO amplitudes.

The paper is organized as follows. In Sec.~\ref{sec:lagrangian} we introduce the effective Lagrangians and the $\delta$ counting. Section~\ref{sec:mixing} derives the NNLO axion-meson mixing relations and determines the even-parity LECs from lattice-QCD data and phenomenological inputs for pseudoscalar masses, decay constants and $\eta-\eta^\prime$ mixing observables. In Sec.~\ref{sec:tff_amplitudes} we give the two-photon amplitudes, the fits to the meson TFF data, and the resulting QCD-induced axion-photon coupling. Section~\ref{sec:conclusions} summarizes our numerical results and their phenomenological implications. We collect in Appendix~\ref{app:mixing_corrections} the higher-order corrections to the mixing matrices.

\section{\boldmath Large-$N_C$ chiral perturbation theory}
\label{sec:lagrangian}

We start from the model-independent Lagrangian describing the axion and its interaction with the QCD topological charge density
\begin{equation} \label{eq:axion_qcd}
	\mathcal{L}_{a}^{\rm QCD} =\frac{1}{2}\partial_\mu a\,\partial^\mu a-\frac{1}{2}m_{a,0}^2a^2-\frac{a}{f_a}\,\frac{\alpha_s}{8\pi}G_{\mu\nu}^{A}\widetilde G^{A\mu\nu},
\end{equation}
where $f_a$ denotes the axion decay constant, and $m_{a,0}$ parameterizes a possible non-QCD contribution to the axion mass. For the QCD axion in the absence of explicit PQ breaking, we can set $m_{a,0}=0$; its physical mass is then generated entirely by nonperturbative QCD effects. Here $\alpha_s$ is the QCD coupling, $G_{\mu\nu}^{A}$ the gluon field strength tensor, and $\widetilde G^{A\mu\nu}=\varepsilon^{\mu\nu\rho\sigma}G^{A}_{\rho\sigma}/2$ its dual, with $\varepsilon_{\mu\nu\rho\sigma}$ the Levi-Civita antisymmetric tensor and $A$ the color index.

To formulate the matching of the QCD axion onto the chiral effective theory, it is useful to first regard the QCD vacuum angle $\theta$ as an external source. We then promote it to a spacetime-dependent field $\theta(x)$ coupled to the topological charge density,
\begin{equation} \label{eq:theta_source}
	\mathcal{L}_{\theta}=-\theta(x)\frac{\alpha_s}{8\pi}G_{\mu\nu}^{A}\widetilde G^{A\mu\nu}.
\end{equation}
The functional derivatives of the QCD generating functional with respect to $\theta(x)$ generate Green functions with insertions of the topological charge density. Here $\theta(x)$ serves as an external source for the topological charge density when matching QCD onto its low-energy effective theory. In large-$N_C$ $U(3)$ ChPT, the pseudoscalar singlet $\psi(x)$ is retained as an explicit degree of freedom, so that the chiral fields are collected in a matrix $U(x)$, with the phase of its determinant defined by $\psi(x)\equiv-i\log(\det U(x))$. The anomalous $U(1)_A$ Ward identity constrains the singlet potential to depend on $\psi$ and $\theta$ through the invariant combination $\psi+\theta$~\cite{Leutwyler:1996sa,Kaiser:2000gs}. At leading order (LO) in the $\delta$ expansion, the effective Lagrangian contains the term $-\tau(\psi+\theta)^2/2$, where $\tau$ coincides with the pure Yang-Mills topological susceptibility at LO in $1/N_C$. This term encodes the anomalous singlet potential and generates the anomalous mass of the pseudoscalar singlet in the absence of an axion. 

The axion can now be incorporated into this framework. At the QCD level, the vacuum angle and the axion couple to the same topological charge density, as given by Eqs.~\eqref{eq:axion_qcd} and \eqref{eq:theta_source}. We can therefore incorporate the axion into the chiral effective theory with the replacement $\theta\to\Theta=\theta+a/f_a$ in the singlet sector. To this end, let us define
\begin{equation} \label{eq:X_definition}
    X\equiv\log(\det U)+i\Theta=i(\psi+\Theta),
\end{equation}
where the external source $\theta(x)$ is retained when constructing the effective Lagrangian and will be set to zero when evaluating the physical amplitudes. In this limit, we have $X=i(\psi+a/f_a)$. The chiral field $U(x)$ transforms under $U(3)_L\otimes U(3)_R$ as $U\to V_R U V_L^\dagger$. Subject to chiral symmetry, Lorentz invariance, parity and charge conjugation, and taking into account the anomalous singlet dependence discussed above, the lowest-order even-intrinsic-parity Lagrangian is then given by~\cite{Leutwyler:1996sa,Kaiser:2000gs}
\begin{equation} \label{eq:LO}
	\mathcal{L}_{\rm even}^{(0)} =
	\frac{F_0^2}{4}\langle u_\mu u^\mu\rangle+\frac{F_0^2}{4}\langle\chi_+\rangle+\frac{F_0^2}{12}M_0^2X^2 ,
\end{equation}
where $\langle\cdots\rangle$ denotes the trace over the flavor space, and 
\begin{equation}
	M_0^2=\frac{6\tau}{F_0^2}.
\end{equation}
The first term in Eq.~\eqref{eq:LO} describes the leading derivative interactions among the pseudoscalar nonet, the second one incorporates explicit chiral symmetry breaking through the light quark masses, while the last one represents the leading effect of the $U(1)_A$ anomaly and contains the axion through $X$. The building blocks appearing in Eq.~\eqref{eq:LO} are defined, respectively, by
\begin{equation}
	u_\mu=i u^\dagger D_\mu U u^\dagger, \qquad \chi_\pm=u^\dagger\chi u^\dagger\pm u\chi^\dagger u, 
\end{equation}
with
\begin{equation}
	U=u^2=\exp\left(\frac{i\sqrt{2}\Phi}{F_0}\right), \qquad \chi=2B(s+ip),
\end{equation}
and
\begin{equation}
	D_\mu U=\partial_\mu U-i(v_\mu+a_\mu)U+iU(v_\mu-a_\mu).
\end{equation}
Here, the pseudoscalar nonet matrix is parametrized as
\begin{equation}
	\Phi=
	\begin{pmatrix}
		\dfrac{\pi^0}{\sqrt{2}}
		+\dfrac{\eta_8}{\sqrt{6}}
		+\dfrac{\eta_0}{\sqrt{3}}
		&
		\pi^+ & K^+
		\\[0.15cm]
		\pi^- &
		-\dfrac{\pi^0}{\sqrt{2}}
		+\dfrac{\eta_8}{\sqrt{6}}
		+\dfrac{\eta_0}{\sqrt{3}}
		&
		K^0
		\\[0.15cm]
		K^- & \bar{K}^0 &
		-\dfrac{2\eta_8}{\sqrt{6}}
		+\dfrac{\eta_0}{\sqrt{3}}
	\end{pmatrix},
	\label{eq:Phi_matrix}
\end{equation}
and $s$, $p$, $v_\mu$, and $a_\mu$ denote the external scalar, pseudoscalar, vector, and axial-vector sources, respectively. 

In the large-$N_C$ $U(3)$ ChPT, the external momenta, quark masses, and $1/N_C$ are treated simultaneously as small expansion parameters, with the counting
\begin{equation}
	p\sim\mathcal{O}(\sqrt{\delta}), \qquad m_q\sim\mathcal{O}(\delta), \qquad \frac{1}{N_C}\sim\mathcal{O}(\delta),
	\label{eq:delta_counting}
\end{equation}
or, equivalently, $p^2\sim m_q\sim1/N_C\sim \mathcal{O}(\delta)$. The scaling of the pseudoscalar decay constant is given by $F_0\sim\mathcal{O}(\sqrt{N_C})$, while that of the quark-condensate related constant by $B\sim\mathcal{O}(N_C^0)$. The effective Lagrangian is separated into its even- and odd-intrinsic-parity sectors,
\begin{equation}
	\mathcal{L}_{\rm eff} = \mathcal{L}_{\rm even}^{(\delta)}
	+ \mathcal{L}_{\rm odd}^{(\delta)},
\end{equation}
with both of these two sectors organized in the combined $\delta$ expansion. For a term with the standard chiral dimension of $D_p$, its order in the combined $\delta$ expansion is determined as
\begin{equation} \label{eq:combined_counting}
	D_\delta = \frac{D_p}{2} + D_{N_C^{-1}},
	\qquad
	D_{N_C^{-1}} = -2+N_{\rm tr}+N_\theta,
\end{equation}
where $N_{\rm tr}$ counts the number of flavor traces, including the implicit ones, and $N_\theta$ denotes the powers of $\psi+\Theta$ and the derivatives of $\Theta$. The singlet combination $\psi+\Theta$ is counted as of $\mathcal{O}(1)$, while $D_\mu\Theta$ carries one power of external momenta, $D_\mu\Theta\sim \mathcal{O}(\sqrt{\delta})$. The additional $1/N_C$ suppression associated with these singlet-source factors is carried by their coefficients. Each additional meson loop raises the order by two powers of $\delta$, and hence the loop corrections first contribute at NNLO. Further details of the counting rules can be found in Refs.~\cite{Kaiser:2000gs,Bickert:2016fgy}.

With the counting prescription specified above, the relevant even-intrinsic-parity Lagrangian is organized as
\begin{equation}
	\mathcal{L}_{\rm even}^{(\delta)}
	=
	\mathcal{L}_{\rm even}^{(0)}
	+
	\mathcal{L}_{\rm even}^{(1)}
	+
	\mathcal{L}_{\rm even}^{(2)}
	+\cdots,
	\label{eq:Leven_expansion}
\end{equation}
where $\mathcal{L}_{\rm even}^{(n)}$ collects terms of $\mathcal{O}(\delta^n)$. The LO Lagrangian is already given in Eq.~\eqref{eq:LO}. The relevant NLO terms read
\begin{align}
	\mathcal{L}_{\rm even}^{(1)}
	=& L_5\langle u_\mu u^\mu\chi_+\rangle
	+\frac{L_8}{2} \langle\chi_+\chi_+ +\chi_-\chi_-\rangle
	-\frac{F_0^2}{12}\Lambda_1D_\mu X D^\mu X
	-\frac{F_0^2}{12}\Lambda_2X\langle\chi_-\rangle,
	\label{eq:NLO}
\end{align}
where the first two terms characterized by $L_5$ and $L_8$ come from the single-trace $\mathcal{O}(p^4)$ operators, while the last two ones associated with $\Lambda_1$ and $\Lambda_2$ parameterize the singlet-sector contributions. At NNLO in $\delta$, the relevant local terms are classified according to their chiral and large-$N_C$ orders as
\begin{equation}
	\mathcal{L}_{\rm even}^{(2)}
	=
	\mathcal{L}_{\rm even}^{(2,N_C^{-1}p^2)}
	+
	\mathcal{L}_{\rm even}^{(2,p^4)}
	+
	\mathcal{L}_{\rm even}^{(2,N_Cp^6)}.
	\label{eq:NNLO}
\end{equation}
The $\mathcal{O}(N_C^{-1}p^2)$ contribution relevant to this study reads
\begin{equation}
	\mathcal{L}_{\rm even}^{(2,N_C^{-1}p^2)}=\frac{F_0^2}{4}v_2^{(2)}X^2\langle\chi_+\rangle,
	\label{eq:NNLOp2}
\end{equation}
while the relevant $\mathcal{O}(p^4)$ terms are given by
\begin{align}
	\mathcal{L}_{\rm even}^{(2,p^4)}
	={}&
	L_4\langle u_\mu u^\mu\rangle\langle\chi_+\rangle+L_6\langle\chi_+\rangle^2+L_7\langle\chi_-\rangle^2+
	L_{18}\langle u_\mu\rangle\langle u^\mu\chi_+\rangle+L_{25}X\langle\chi_+\chi_-\rangle
	\nonumber\\[0.10cm]
	&+L_{46}D_\mu\Theta\langle u^\mu\chi_+\rangle+iL_{53}D^\mu D_\mu\Theta\langle\chi_-\rangle .
	\label{eq:NNLOp4}
\end{align}
Finally, the leading single-trace $\mathcal{O}(N_Cp^6)$ terms needed for the present calculation read
\begin{align}
	\mathcal{L}_{\rm even}^{(2,N_Cp^6)}
	={}&C_{12}\langle\chi_+h_{\mu\nu}h^{\mu\nu}\rangle+C_{14}\langle u_\mu u^\mu\chi_+^2\rangle+ C_{17}
	\langle\chi_+u_\mu\chi_+u^\mu\rangle\nonumber\\[0.10cm]
	&+C_{19}\langle\chi_+^3\rangle+C_{31}\langle\chi_-^2\chi_+\rangle ,
	\label{eq:NNLOp6}
\end{align}
where
\begin{equation}
	h_{\mu\nu}=\nabla_\mu u_\nu+\nabla_\nu u_\mu .
\end{equation}

The odd-intrinsic-parity sector starts with the Wess-Zumino-Witten (WZW) action, which accounts for the chiral anomaly~\cite{Wess:1971yu,Witten:1983tw}. In the $\delta$ counting, the WZW contribution is of $\mathcal{O}(N_Cp^4)\sim\mathcal{O}(\delta)$, and the corresponding Lagrangian is organized as
\begin{equation}
	\mathcal{L}_{\rm odd}^{(\delta)}=\mathcal{L}_{\rm WZW}^{(1)}+\mathcal{L}_{\epsilon}^{(2)}+\mathcal{L}_{\epsilon}^{(3)}+\cdots .
	\label{eq:Lodd}
\end{equation}
For electromagnetic interactions, we take
\begin{equation}
	r_\mu=l_\mu=-eQA_\mu,
	\qquad
	Q={\rm diag}\left(\frac{2}{3},-\frac{1}{3},-\frac{1}{3}\right).
\end{equation}
The part of the WZW Lagrangian relevant for one pseudoscalar and two photons is given explicitly by
\begin{equation}
	\mathcal{L}_{\rm WZW}^{(1)}=-\frac{\sqrt{2}N_Ce^2}{8\pi^2F_0}\epsilon^{\mu\nu\alpha\beta}\partial_\mu A_\nu\partial_\alpha A_\beta\langle Q^2\Phi\rangle .
	\label{eq:WZW}
\end{equation}
At NLO, $\mathcal{L}_{\epsilon}^{(2)}$ contains contributions of $\mathcal{O}(p^4)$ and $\mathcal{O}(N_Cp^6)$. For the two-photon processes considered here, the relevant $\mathcal{O}(p^4)$ terms read~\cite{Kaiser:2000gs}
\begin{align}
	\mathcal{L}_{\epsilon}^{(2,p^4)}
	={}& \tilde{L}_2(\psi+\Theta)\left\langle  \tilde{R}_{\mu\nu}U L^{\mu\nu}U^\dagger\right\rangle
+ \tilde{L}_3(\psi+\Theta)\left\langle \tilde{R}_{\mu\nu}R^{\mu\nu}+\tilde{L}_{\mu\nu}L^{\mu\nu}\right\rangle ,
	\label{eq:oddp4}
\end{align}
The odd-intrinsic-parity Lagrangian at $\mathcal{O}(p^6)$ has been constructed in $SU(3)$ ChPT in Refs.~\cite{Ebertshauser:2001nj,Bijnens:2001bb} and subsequently generalized to $U(3)$ ChPT in Ref.~\cite{Jiang:2014via}. The relevant $\mathcal{O}(N_Cp^6)$ terms are given by
\begin{align}
	\mathcal{L}_{\epsilon}^{(2,N_Cp^6)}
	={}&
	iL_{3}^{6,\epsilon}\epsilon^{\mu\nu\alpha\beta}\left\langle(\chi)_+\left[(G_{\mu\nu})_+(H_{\alpha\beta})_+-(H_{\alpha\beta})_+(G_{\mu\nu})_+\right]\right\rangle\nonumber\\[0.10cm]
	&+iL_{8}^{6,\epsilon}\epsilon^{\mu\nu\alpha\beta}\left\langle(\chi)_-(G_{\mu\nu})_+(G_{\alpha\beta})_+\right\rangle\nonumber\\[0.10cm]
	&+iL_{19}^{6,\epsilon}\epsilon^{\mu\nu\alpha\beta}\left\langle(D^\lambda G_{\lambda\mu})_+\left[(G_{\nu\alpha})_+(D_\beta U)_-+(D_\beta U)_-(G_{\nu\alpha})_+\right]\right\rangle .
	\label{eq:Lodd_NLO_p6}
\end{align}
At NNLO, the local $\mathcal{O}(p^6)$ terms relevant for the two-photon amplitudes and TFFs of a pseudoscalar read
\begin{align}
		\mathcal{L}_{\epsilon}^{(3,p^6)}
		={}&iL_{9}^{6,\epsilon}\epsilon^{\mu\nu\alpha\beta}\langle(\chi)_-\rangle\left\langle(G_{\mu\nu})_+(G_{\alpha\beta})_+\right\rangle+L_{237}\epsilon^{\mu\nu\lambda\rho}\langle f_{+\mu\nu}\rangle\left\langle f_{+\lambda}{}^{\sigma}h_{\rho\sigma}\right\rangle\nonumber\\[0.10cm]
		&+L_{238}\epsilon^{\mu\nu\lambda\rho}\langle f_{+\mu\nu}\rangle\left\langle\nabla^{\sigma}f_{+\lambda\sigma}u_{\rho}
	   \right\rangle+L_{239}\epsilon^{\mu\nu\lambda\rho}\left\langle f_{+\mu\nu}\nabla^{\sigma}f_{+\lambda\sigma}\right\rangle\langle u_{\rho}\rangle\nonumber\\[0.10cm]
		&+iL_{258}\epsilon^{\mu\nu\lambda\rho}\langle f_{+\mu\nu}\rangle\left\langle f_{+\lambda\rho}\chi_-\right\rangle+\Lambda_{442}\epsilon^{\mu\nu\lambda\rho}(\psi+\Theta)\left\langle f_{+\mu\nu}f_{+\lambda\rho}\chi_+\right\rangle .
		\label{eq:oddNNLOp6}
	\end{align}
For the electromagnetic source considered here, $\langle f_+^{\mu\nu}\rangle=0$, such that the terms proportional to $L_{237}$, $L_{238}$ and $L_{258}$ do not contribute to the two-photon amplitudes. The additional building blocks are given, respectively, by
\begin{align}
	G_{\mu\nu}&=R_{\mu\nu}U+UL_{\mu\nu},
	&f_{\pm}^{\mu\nu}&=uL^{\mu\nu}u^\dagger\pm u^\dagger R^{\mu\nu}u ,\nonumber \\[0.10cm] 
	R_{\mu\nu}&=\partial_\mu r_\nu-\partial_\nu r_\mu-i[r_\mu,r_\nu],&L_{\mu\nu}&=\partial_\mu l_\nu-\partial_\nu l_\mu-i[l_\mu,l_\nu],\nonumber\\[0.10cm]
	(A)_\pm&=u^\dagger A u^\dagger\pm uA^\dagger u,	&H_{\mu\nu}&=R_{\mu\nu}U-UL_{\mu\nu}.
\end{align}
with
\begin{equation}
	\tilde{R}_{\mu\nu}
	=\frac{1}{2}\epsilon_{\mu\nu\alpha\beta}R^{\alpha\beta},
	\qquad
	\tilde{L}_{\mu\nu}
	=\frac{1}{2}\epsilon_{\mu\nu\alpha\beta}L^{\alpha\beta}.
\end{equation}
The corresponding LECs will be constrained by using the two-photon decay amplitudes and the singly virtual TFFs, to be detailed in the next two sections.

\section{Axion-meson mixing and relevant low-energy constants}
\label{sec:mixing}

\subsection{Diagonalization of the axion-meson quadratic Lagrangian}
\label{subsec:diagonalization}

At LO, the kinetic terms are diagonal and canonically normalized, and the mixing is therefore determined by the mass matrix. As in Ref.~\cite{Gao:2022xqz}, we first diagonalize the $\eta_8-\eta_0$ subsystem in the isospin limit,
\begin{equation}
	\begin{pmatrix}
		\mathring{\eta}\\
		\mathring{\eta}^\prime
	\end{pmatrix}
	=
	\begin{pmatrix}
		c_\theta & -s_\theta\\
		s_\theta &  c_\theta
	\end{pmatrix}
	\begin{pmatrix}
		\eta_8\\
		\eta_0
	\end{pmatrix},
	\label{eq:LO_eta_rotation}
\end{equation}
where $c_\theta=\cos\theta$ and $s_\theta=\sin\theta$. Including the leading strong-isospin-breaking and axion contributions, we introduce the LO diagonal basis
\begin{equation}
	\bar\Phi
	= \left(\bar\pi^0,\, \bar\eta,\, \bar\eta^\prime,\, \bar{a}\right)^{T}
	=
	V^{(0)}\,\left(\pi^0,\, \mathring{\eta},\, \mathring{\eta}^\prime,\,  a
	\right)^{T},
	\label{eq:LO_four_state_rotation}
\end{equation}
with
\begin{equation}
	V^{(0)}
	=
	\begin{pmatrix}
		1 & -v_{12} & -v_{13} & -v_{14}\\
		v_{12} & 1 & 0 & -v_{24}\\
		v_{13} & 0 & 1 & -v_{34}\\
		v_{14} & v_{24} & v_{34} & 1
	\end{pmatrix}
	+\cdots .
	\label{eq:V0}
\end{equation}
For the field mixing, we keep terms linear in $\epsilon=B(m_u-m_d)$ and in $F_0/f_a$, while including the mixed $\mathcal{O}(\epsilon F_0/f_a)$ contributions that generate the leading axion-pion mixing. The ellipsis in Eq.~\eqref{eq:V0} contains the quadratic products of the mixing parameters required to preserve $V^{(0)}V^{(0)T}=I$ at the considered order. In particular, the axion-pion entries read 
\begin{align}
	[V^{(0)}]_{14}
	&=-v_{14}+\frac12\left(v_{12}v_{24}+v_{13}v_{34}\right),\nonumber\\
    [V^{(0)}]_{41}
	&=\phantom{-}v_{14}+\frac12\left(v_{12}v_{24}+v_{13}v_{34}\right).
	\label{eq:V0_axion_pion_entries}
\end{align}
Thus, $v_{14}=\tfrac12[(V^{(0)})_{41}-(V^{(0)})_{14}]$ at this order. These quadratic terms are included consistently when diagonalizing the LO mass matrix. The terms of $\mathcal{O}(F_0^2/f_a^2)$ are also kept to obtain the leading QCD contribution to the axion mass.

The coefficients $v_{12}$, $v_{13}$, $v_{24}$, and $v_{34}$ coincide with those given in Ref.~\cite{Gao:2022xqz}. The parameter $v_{14}$ is fixed by diagonalizing the LO mass matrix
with the quadratic terms in $V^{(0)}$ included. Its relation to the coefficient $v_{14}^{\rm ref}$ quoted in Eq.~(3.8) of Ref.~\cite{Gao:2022xqz} is given by
\begin{equation}
	v_{14}=v_{14}^{\rm ref}+\frac{m_{a,0}^2+\bar{m}_\pi^2}{2(m_{a,0}^2-\bar{m}_\pi^2)}
	\left(v_{12}v_{24}+v_{13}v_{34}\right),
	\label{eq:v14_convention}
\end{equation}
where $m_{a,0}$ is the bare axion mass. These coefficients, together with the quadratic terms in
Eq.~\eqref{eq:V0}, are used consistently in the higher-order bilinear expressions given below.

For later convenience, we collect the LO meson masses and the $\eta-\eta^\prime$ mixing angle in the isospin limit. We define
\begin{equation}
	\bar{m}_\pi^2=2B\hat m,\qquad\bar{m}_K^2=B(\hat m+m_s),\qquad \Delta^2=\bar{m}_K^2-\bar{m}_\pi^2,
	\label{eq:LO_meson_masses}
\end{equation}
with $\hat m=(m_u+m_d)/2$. The LO $\eta$ and $\eta^\prime$ masses are then given, respectively, by
\begin{align}
	\bar{m}_\eta^2
	&=
	\bar{m}_K^2+\frac{M_0^2}{2}
	-\frac12
	\sqrt{
		M_0^4
		-\frac43M_0^2\Delta^2
		+4\Delta^4
	},
	\nonumber\\[0.10cm]
	\bar{m}_{\eta^\prime}^2
	&=
	\bar{m}_K^2+\frac{M_0^2}{2}
	+\frac12
	\sqrt{
		M_0^4
		-\frac43M_0^2\Delta^2
		+4\Delta^4
	}.
	\label{eq:LO_eta_masses}
\end{align}
The corresponding LO mixing angle satisfies
\begin{equation}
	\tan 2\theta=-\frac{4\sqrt2\,\Delta^2}{3M_0^2-2\Delta^2},
	\label{eq:LO_theta}
\end{equation}
where the branch is chosen such that $\theta\to 0$ in the $SU(3)$-symmetric limit.

For the minimal QCD axion, $m_{a,0}=0$, and the axion mass obtained from the four-state diagonalization at LO in $1/f_a^2$ is given by
\begin{equation}
	\bar{m}_a^2=\frac{M_0^2F_0^2}{6f_a^2}\left(1-\frac{c_\theta^2M_0^2}{\bar{m}_{\eta^\prime}^2}-\frac{s_\theta^2M_0^2}{\bar{m}_\eta^2}\right)+\mathcal{O}(\epsilon^2).
	\label{eq:LO_axion_mass}
\end{equation}
At fixed $\hat m=(m_u+m_d)/2$ and $m_s$, the QCD-axion mass is invariant under exchange of $m_u\leftrightarrow m_d$, and its leading strong isospin-breaking correction is quadratic in $\epsilon$.

We now extend the above mixing formalism to NNLO in the $\delta$ expansion. After the LO diagonalization, all remaining mixings are perturbative. In addition to the kinetic and mass corrections present already at NLO, the four-derivative bilinear terms appear for the first time at NNLO. Introducing
\begin{equation}
	\eta_A\equiv\bar\Phi,
	\label{eq:etaA}
\end{equation}
the bilinear Lagrangian through NNLO can be written in a compact form as
\begin{equation}
	\mathcal{L}_{\rm bil}=\frac{1}{2}\partial_\mu\eta_A^T\mathcal{K}_A\partial^\mu\eta_A-\frac{1}{2}\eta_A^T\mathcal{M}_A^2\eta_A+\frac{1}{2}\Box\eta_A^T\mathcal{C}_A\Box\eta_A .
	\label{eq:bilinear_NNLO}
\end{equation}
The symmetric kinetic matrix is parameterized as
\begin{equation}
	\mathcal{K}_A=
	\begin{pmatrix}
		1+\delta_k^{\pi,\mathrm{NLO+NNLO}}
		&
		\delta_k^{\pi^0\eta,\mathrm{NLO+NNLO}}
		&
		\delta_k^{\pi^0\eta^\prime,\mathrm{NLO+NNLO}}
		&
		\delta_k^{\pi^0a,\mathrm{NLO+NNLO}}
		\\[0.10cm]
		\delta_k^{\pi^0\eta,\mathrm{NLO+NNLO}}
		&
		1+\delta_k^{\eta\eta,\mathrm{NLO+NNLO}}
		&
		\delta_k^{\eta\eta^\prime,\mathrm{NLO+NNLO}}
		&
		\delta_k^{\eta a,\mathrm{NLO+NNLO}}
		\\[0.10cm]
		\delta_k^{\pi^0\eta^\prime,\mathrm{NLO+NNLO}}
		&
		\delta_k^{\eta\eta^\prime,\mathrm{NLO+NNLO}}
		&
		1+\delta_k^{\eta^\prime\eta^\prime,\mathrm{NLO+NNLO}}
		&
		\delta_k^{\eta^\prime a,\mathrm{NLO+NNLO}}
		\\[0.10cm]
		\delta_k^{\pi^0a,\mathrm{NLO+NNLO}}
		&
		\delta_k^{\eta a,\mathrm{NLO+NNLO}}
		&
		\delta_k^{\eta^\prime a,\mathrm{NLO+NNLO}}
		&
		1+\delta_k^{aa,\mathrm{NLO+NNLO}}
	\end{pmatrix},
	\label{eq:KA}
\end{equation}
while the mass matrix takes the form
\begin{equation}
	\mathcal{M}_A^2=
	\begin{pmatrix}
		\bar{m}_\pi^2+\delta_{m^2}^{\pi,\mathrm{NLO+NNLO}}
		&
		\delta_{m^2}^{\pi\eta,\mathrm{NLO+NNLO}}
		&
		\delta_{m^2}^{\pi\eta^\prime,\mathrm{NLO+NNLO}}
		&
		\delta_{m^2}^{\pi a,\mathrm{NLO+NNLO}}
		\\[0.10cm]
		\delta_{m^2}^{\pi\eta,\mathrm{NLO+NNLO}}
		&
		\bar{m}_\eta^2+\delta_{m^2}^{\eta,\mathrm{NLO+NNLO}}
		&
		\delta_{m^2}^{\eta\eta^\prime,\mathrm{NLO+NNLO}}
		&
		\delta_{m^2}^{\eta a,\mathrm{NLO+NNLO}}
		\\[0.10cm]
		\delta_{m^2}^{\pi\eta^\prime,\mathrm{NLO+NNLO}}
		&
		\delta_{m^2}^{\eta\eta^\prime,\mathrm{NLO+NNLO}}
		&
		\bar{m}_{\eta^\prime}^2+\delta_{m^2}^{\eta^\prime,\mathrm{NLO+NNLO}}
		&
		\delta_{m^2}^{\eta^\prime a,\mathrm{NLO+NNLO}}
		\\[0.10cm]
		\delta_{m^2}^{\pi a,\mathrm{NLO+NNLO}}
		&
		\delta_{m^2}^{\eta a,\mathrm{NLO+NNLO}}
		&
		\delta_{m^2}^{\eta^\prime a,\mathrm{NLO+NNLO}}
		&
		\bar{m}_a^2+\delta_{m^2}^{aa,\mathrm{NLO+NNLO}}
	\end{pmatrix}.
	\label{eq:MA}
\end{equation}
The four-derivative coefficients are collected in
\begin{equation}
	\mathcal{C}_A=
	\begin{pmatrix}
		\delta_{\pi^0}^\prime &
		\delta_{\eta\pi^0}^\prime &
		\delta_{\eta^\prime\pi^0}^\prime &
		\delta_{a\pi^0}^\prime
		\\
		\delta_{\eta\pi^0}^\prime &
		\delta_{\eta}^\prime &
		\delta_{\eta\eta^\prime}^\prime &
		\delta_{a\eta}^\prime
		\\
		\delta_{\eta^\prime\pi^0}^\prime &
		\delta_{\eta\eta^\prime}^\prime &
		\delta_{\eta^\prime}^\prime &
		\delta_{a\eta^\prime}^\prime
		\\
		\delta_{a\pi^0}^\prime &
		\delta_{a\eta}^\prime &
		\delta_{a\eta^\prime}^\prime &
		\delta_a^\prime
	\end{pmatrix}.
	\label{eq:CA}
\end{equation}
The kinetic and mass coefficients in Eqs.~\eqref{eq:KA} and \eqref{eq:MA} contain both their NLO and NNLO contributions, with the latter including additionally the local NNLO terms and the one-loop corrections. In contrast, the four-derivative terms encoded in $\mathcal{C}_A$ contribute first at NNLO. Their explicit expressions are collected in Appendix~\ref{app:mixing_corrections}.

The structure of Eq.~\eqref{eq:bilinear_NNLO} naturally leads to a three-step diagonalization procedure.  We first eliminate the four-derivative terms, subsequently bring the kinetic terms to the canonical form, and finally remove the remaining mass mixing by an orthogonal transformation. In the first step, the four-derivative terms are eliminated by the perturbative field redefinition
\begin{equation}
	\eta_A=\left(\mathds{1}+\frac{1}{2}\mathcal{C}_A\Box\right)\tilde{\eta}_A ,
	\label{eq:CA_redefinition}
\end{equation}
Since the field redefinition proportional to $\mathcal{C}_A\Box$ starts at NNLO, its products with the NLO corrections contribute only beyond the accuracy considered here. Consequently, only the LO mass matrix enters the induced kinetic correction. Through NNLO, the bilinear Lagrangian therefore becomes
\begin{equation}
	\mathcal{L}_{\rm bil}=\frac{1}{2}\partial_\mu\tilde{\eta}_A^T\mathcal{K}_B\partial^\mu\tilde{\eta}_A-\frac{1}{2}\tilde{\eta}_A^T\mathcal{M}_A^2\tilde{\eta}_A ,
	\label{eq:bilinear_after_CA}
\end{equation}
where
\begin{equation}
	\mathcal{K}_B=\mathcal{K}_A+\frac{1}{2}\left(\mathcal{C}_A\bar{\mathcal{M}}^{\,2}+\bar{\mathcal{M}}^{\,2}\mathcal{C}_A
	\right),
	\label{eq:KB}
\end{equation}
and
\begin{equation}
 \bar{\mathcal{M}}^{\,2}=\operatorname{diag}\left(\bar{m}_\pi^2,\,\bar{m}_\eta^2,\,\bar{m}_{\eta^\prime}^2,\,\bar{m}_a^2\right).
	\label{eq:Mbar_matrix}
\end{equation}

After eliminating the four-derivative structures, the remaining kinetic matrix is generally neither diagonal nor canonically normalized. In the second step, we therefore introduce the symmetric normalization matrix
\begin{equation}
	\sqrt Z=
	\begin{pmatrix}
		1-d_{11}^{(1)}-d_{11}^{(2)}
		&
		-d_{12}^{(1)}-d_{12}^{(2)}
		&
		-d_{13}^{(1)}-d_{13}^{(2)}
		&
		-d_{14}^{(1)}-d_{14}^{(2)}
		\\[0.10cm]
		-d_{12}^{(1)}-d_{12}^{(2)}
		&
		1-d_{22}^{(1)}-d_{22}^{(2)}
		&
		-d_{23}^{(1)}-d_{23}^{(2)}
		&
		-d_{24}^{(1)}-d_{24}^{(2)}
		\\[0.10cm]
		-d_{13}^{(1)}-d_{13}^{(2)}
		&
		-d_{23}^{(1)}-d_{23}^{(2)}
		&
		1-d_{33}^{(1)}-d_{33}^{(2)}
		&
		-d_{34}^{(1)}-d_{34}^{(2)}
		\\[0.10cm]
		-d_{14}^{(1)}-d_{14}^{(2)}
		&
		-d_{24}^{(1)}-d_{24}^{(2)}
		&
		-d_{34}^{(1)}-d_{34}^{(2)}
		&
		1-d_{44}^{(1)}-d_{44}^{(2)}
	\end{pmatrix},
	\label{eq:sqrtZ}
\end{equation}
and define
\begin{equation}
	\eta_B=\sqrt Z\,\tilde{\eta}_A .
\end{equation}
The coefficients $d_{ij}^{(1)}$ and $d_{ij}^{(2)}$ are fixed by requiring that
\begin{equation}
	\left(\sqrt Z^{-1}\right)^T\mathcal{K}_B\sqrt Z^{-1}=\mathds{1}+\mathcal{O}(\delta^3).
	\label{eq:canonical_condition}
\end{equation}
To write the result in a compact form, we use $1,2,3,4\leftrightarrow\pi^0,\eta,\eta^\prime,a$, and denote the entries of $\mathcal{C}_A$ by $\delta_{ij}^\prime$, with $\delta_{ii}^\prime\equiv\delta_i^\prime$. The solution is then given by
\begin{align}
	d_{ij}^{(1)}
	&=-\frac{1}{2}\delta_k^{ij,\mathrm{NLO}},\label{eq:d1_general}\\[0.10cm]
	d_{ij}^{(2)}
	&=\frac{1}{8}\sum_{\ell=1}^{4}\delta_k^{i\ell,\mathrm{NLO}}\delta_k^{\ell j,\mathrm{NLO}}-\frac{1}{2}\delta_k^{ij,\mathrm{NNLO}}-\frac{1}{4}\left(\bar{m}_i^2+\bar{m}_j^2\right) \delta_{ij}^\prime ,
	\label{eq:d2_general}
\end{align}
summarizing all ten independent elements of the symmetric matrix $\sqrt Z$. The three terms in Eq.~\eqref{eq:d2_general} originate from products of two NLO normalization corrections, the genuine NNLO kinetic corrections, and the removal of the four-derivative terms, respectively.

Once the kinetic terms have been brought to the canonical form, the transformed mass matrix is given by
\begin{equation}
	\mathcal{M}_B^2=\left(\sqrt Z^{-1}\right)^T\mathcal{M}_A^2\sqrt Z^{-1}=\bar{\mathcal{M}}^{\,2}+\Delta\mathcal{M}_B^{2,(1)}+\Delta\mathcal{M}_B^{2,(2)} .
	\label{eq:MB}
\end{equation}
Writing
\begin{equation}
	\mathcal{M}_A^2=\bar{\mathcal{M}}^{\,2}+\Delta\mathcal{M}_A^{2,(1)}+\Delta\mathcal{M}_A^{2,(2)},
\end{equation}
and introducing the symmetric matrices $D^{(n)}$ through $(D^{(n)})_{ij}=d_{ij}^{(n)}$, one obtains
\begin{align}
	\Delta\mathcal{M}_B^{2,(1)}
	={}&\Delta\mathcal{M}_A^{2,(1)}+\left\{D^{(1)},\bar{\mathcal{M}}^{\,2}\right\},
	\label{eq:MB1}\\[0.10cm]
	\Delta\mathcal{M}_B^{2,(2)}
	={}&\Delta\mathcal{M}_A^{2,(2)}+\left\{D^{(2)}+\left(D^{(1)}\right)^2,\bar{\mathcal{M}}^{\,2}
	\right\} +D^{(1)}\bar{\mathcal{M}}^{\,2} D^{(1)}+\left\{D^{(1)},\Delta\mathcal{M}_A^{2,(1)} \right\},
	\label{eq:MB2}
\end{align}
where $\{A,B\}=AB+BA$ denotes the anticommutator.

The remaining off-diagonal structures reside entirely in the mass matrix and can be, therefore, removed by an orthogonal transformation. To this end, we define
\begin{equation}
	\eta_P=O\,\eta_B,\qquad \eta_P= \left(\pi^0,\, \eta,\, \eta^\prime,\, a \right)^{T},
	\label{eq:physical_fields}
\end{equation}
where the orthogonal matrix is conveniently parameterized through an antisymmetric generator
\begin{equation}
	O=e^\Omega=\mathds{1}+\Omega^{(1)}+\Omega^{(2)}+\frac{1}{2}\left(\Omega^{(1)}\right)^2
	+\mathcal{O}(\delta^3),
	\label{eq:Oexpansion}
\end{equation}
with
\begin{equation}
	\Omega=
	\begin{pmatrix}
		0
		&
		-\omega_{12}^{(1)}-\omega_{12}^{(2)}
		&
		-\omega_{13}^{(1)}-\omega_{13}^{(2)}
		&
		-\omega_{14}^{(1)}-\omega_{14}^{(2)}
		\\[0.10cm]
		\omega_{12}^{(1)}+\omega_{12}^{(2)}
		&
		0
		&
		-\omega_{23}^{(1)}-\omega_{23}^{(2)}
		&
		-\omega_{24}^{(1)}-\omega_{24}^{(2)}
		\\[0.10cm]
		\omega_{13}^{(1)}+\omega_{13}^{(2)}
		&
		\omega_{23}^{(1)}+\omega_{23}^{(2)}
		&
		0
		&
		-\omega_{34}^{(1)}-\omega_{34}^{(2)}
		\\[0.10cm]
		\omega_{14}^{(1)}+\omega_{14}^{(2)}
		&
		\omega_{24}^{(1)}+\omega_{24}^{(2)}
		&
		\omega_{34}^{(1)}+\omega_{34}^{(2)}
		&
		0
	\end{pmatrix}.
	\label{eq:Omega}
\end{equation}
For the coupled four-field system, the quadratic term in Eq.~\eqref{eq:Oexpansion} contains products of different mixing entries and preserves orthogonality through NNLO. In particular, the mixed $\epsilon/f_a$ contributions are kept at the working order. The following perturbative expressions assume nondegenerate LO masses and small mixing corrections compared with the corresponding squared-mass splittings. The parameters $\omega_{ij}^{(1,2)}$ are determined by imposing that 
\begin{equation}
	O\mathcal{M}_B^2O^T=\operatorname{diag}\left(m_{\pi^0}^2,\,m_\eta^2,\,m_{\eta^\prime}^2,\,
   m_a^2\right),
	\label{eq:mass_diagonal_condition}
\end{equation}
through NNLO. At NLO, the six independent mixing parameters are described by a single expression
\begin{equation}
	\omega_{ij}^{(1)}
	=
	\frac{
		\left(\Delta\mathcal{M}_B^{2,(1)}\right)_{ij}
	}{
		\bar{m}_j^2-\bar{m}_i^2
	}
	=
	\frac{
		2\delta_{m^2}^{ij,\mathrm{NLO}}
		-
		(\bar{m}_i^2+\bar{m}_j^2)
		\delta_k^{ij,\mathrm{NLO}}
	}{
		2(\bar{m}_j^2-\bar{m}_i^2)
	},
	\qquad i<j .
	\label{eq:omega1_general}
\end{equation}
This reproduces the corresponding NLO four-state mixing relations. At NNLO, expanding
$O\mathcal{M}_B^2O^T$ consistently to the second order in $\delta$ gives
\begin{equation}
	\omega_{ij}^{(2)}=\frac{1}{\bar{m}_j^2-\bar{m}_i^2}\left\{\left(\Delta\mathcal{M}_B^{2,(2)}\right)_{ij}+\left[\Omega^{(1)},\Delta\mathcal{M}_B^{2,(1)}\right]_{ij}
	+\frac{1}{2}\left[\Omega^{(1)},\left[\Omega^{(1)},\bar{\mathcal{M}}^{\,2}\right]\right]_{ij}
	\right\},\qquad i<j .
	\label{eq:omega2_general}
\end{equation}
where $[A,B]=AB-BA$ denotes the commutator. Equation~\eqref{eq:omega2_general} provides a compact expression for all six NNLO mixing parameters and automatically incorporates the genuine NNLO mass corrections, the NNLO kinetic normalization, the four-derivative contributions and the products of lower-order field transformations.

Combining the above three steps, the LO diagonal fields can finally be expressed in terms of the physical fields as
\begin{equation}
	\eta_A=\left(\mathds{1}+\frac{1}{2}\mathcal{C}_A\Box\right)\sqrt Z^{-1}O^T\eta_P.
	\label{eq:full_backward_transformation}
\end{equation}
This transformation is subsequently truncated consistently in the $\delta$ expansion, in strong isospin breaking, and in $1/f_a$, and provides the field relation required for the calculation of the physical observables. The physical masses are obtained from the diagonal entries of the same transformed mass matrix as given by Eq.~\eqref{eq:mass_diagonal_condition}, and they are given up to NNLO by
\begin{align}
	m_i^2
	={}&
	\bar{m}_i^2+\left(\Delta\mathcal{M}_B^{2,(1)}\right)_{ii}+\left(\Delta\mathcal{M}_B^{2,(2)}
	\right)_{ii}+\left[\Omega^{(1)},\Delta\mathcal{M}_B^{2,(1)}\right]_{ii}
	+\frac{1}{2}\Bigl[\Omega^{(1)},\left[\Omega^{(1)},\bar{\mathcal{M}}^{\,2}\right]\Bigr]_{ii},
	\label{eq:physical_masses_NNLO}
\end{align}
for $i=\pi^0$, $\eta$, $\eta^\prime$, and $a$. 

\subsection{Meson observables}
\label{sec:lattice_observables}

We determine the even-intrinsic-parity LECs from a joint fit to lattice-QCD data and phenomenological inputs for meson observables. The fit uses isospin-limit expressions and neglects axion-induced corrections, which start at $\mathcal{O}(1/f_a^2)$. Strong-isospin-breaking corrections to the $\eta$ and $\eta^\prime$ masses and to the parameters of their two-angle parametrization start at $\mathcal{O}(\epsilon^2)$ and can therefore be neglected at the working order. Following Refs.~\cite{Guo:2015xva,Gao:2022xqz}, we use the two-angle parametrization of the canonically normalized $\eta$ and $\eta^\prime$ fields
\begin{equation}
 \begin{pmatrix}\eta\\
 \eta^\prime\end{pmatrix}
 =\frac{1}{F_0}
 \begin{pmatrix}
 F_8\cos\theta_8&-\mathcal{F}_0\sin\theta_0\\
 F_8\sin\theta_8& \mathcal{F}_0\cos\theta_0
 \end{pmatrix}
 \begin{pmatrix}\eta_8\\\eta_0\end{pmatrix}.
 \label{eq:fit_octet_singlet}
\end{equation}
Here $F_8$ and $\mathcal{F}_0$ are the octet and singlet decay constant parameters of this two-angle mixing parametrization, with $\mathcal{F}_0$ distinct from the chiral-limit parameter $F_0$ in the Lagrangian. In the quark-flavor basis specified by $\eta_q=(\eta_8+\sqrt2\eta_0)/\sqrt3$ and $\eta_s=(-\sqrt2\eta_8+\eta_0)/\sqrt3$, the corresponding relation is given by
\begin{equation}
 \begin{pmatrix}\eta\\
 \eta^\prime\end{pmatrix}
 =\frac{1}{F_0}
 \begin{pmatrix}
 F_q\cos\theta_q&-F_s\sin\theta_s\\
 F_q\sin\theta_q& F_s\cos\theta_s
 \end{pmatrix}
 \begin{pmatrix}\eta_q\\
 \eta_s\end{pmatrix}.
 \label{eq:fit_quark_flavor}
\end{equation}
These parameters follow from the mesonic field transformation derived above and expanded to the working order. We introduce two independent angles and compare their average, $\bar\theta_{qs}=(\theta_q+\theta_s)/2$, with the lattice mixing-angle determination, as in Ref.~\cite{Gao:2022xqz}. The meson masses are obtained from Eq.~\eqref{eq:physical_masses_NNLO}, while the decay constants are conveniently written as
\begin{equation}
 F_P=F_0\left[1+d_P^{(1)}+d_P^{(2)}\right],
 \label{eq:fit_charged_decay}
\end{equation}
where $d_P^{(1)}=\frac{4L_5m_P^2}{F_0^2}$, and $d_P^{(2)}$ contains the NNLO local terms and the one-loop corrections, for $P=\pi$ and $K$. We express these quantities in terms of $F_0$, corresponding to the $F$ convention of Ref.~\cite{Guo:2015xva}, throughout this paper. The ratios of masses and decay constants are also expanded to the same order; for example, we have 
\begin{equation}
 \frac{F_K}{F_\pi}=1+d_K^{(1)}-d_\pi^{(1)}+d_K^{(2)}-d_\pi^{(2)}+\bigl(d_\pi^{(1)}\bigr)^2-d_K^{(1)}d_\pi^{(1)}.
 \label{eq:fit_decay_ratio}
\end{equation}
The NNLO terms in Eqs.~\eqref{eq:fit_charged_decay} and \eqref{eq:fit_decay_ratio} correspond to those of Eqs.~(2.29), (2.32), and (2.34) of Ref.~\cite{Guo:2015xva}, with $F=F_0$. The same order-by-order expansion applies to the normalization parameters $F_8$, $\mathcal{F}_0$, $F_q$, and $F_s$, as well as to the mixing angles in Eqs.~\eqref{eq:fit_octet_singlet} and \eqref{eq:fit_quark_flavor}.

For the chiral extrapolation, we adopt a trajectory with the strange-quark mass fixed at its physical value~\cite{Guo:2015xva}. Denoting the LO pion and kaon mass parameters by $\bar{m}_\pi^2$ and $\bar{m}_K^2$ respectively, we impose that
\begin{equation}
 \bar{m}_K^2(m_\pi^2)
 =\bar{m}_{K,\mathrm{phys}}^2+\frac12\left[\bar{m}_\pi^2(m_\pi^2)-\bar{m}_{\pi,\mathrm{phys}}^2\right], \qquad
 \left(\frac{m_s}{\hat m}\right)_{\mathrm{phys}}=\frac{2\bar{m}_{K,\mathrm{phys}}^2}{\bar{m}_{\pi,\mathrm{phys}}^2}-1,
 \label{eq:fit_strange_trajectory}
\end{equation}
The LO mass parameters are obtained by perturbatively inverting the pion and kaon mass formulas; the quark-mass ratio is also expanded to NNLO. For each lattice value of $m_\pi^2$, we evaluate the LO $\eta$ and $\eta^\prime$ masses and their mixing angle along the same trajectory. These LO masses are used in the corresponding loop functions. 

\subsection{Fit strategy and results}
\label{sec:lattice_fit_results}

We include the $\eta$ and $\eta^\prime$ mass data from ETMC~\cite{Ottnad:2017bjt}, UKQCD~\cite{Gregory:2011sg}, RBC/UKQCD~\cite{Christ:2010dd}, HSC~\cite{Dudek:2011tt}, and RQCD~\cite{Bali:2021qem}. The mixing angle and the ratios $F_q/F_\pi$ and $F_s/F_K$ are taken from ETMC~\cite{Ottnad:2017bjt}. We use RBC/UKQCD data for $F_\pi$, $F_K$ and $m_K$~\cite{RBC:2010qam,RBC:2012cbl}, and BMW data for $F_K/F_\pi$~\cite{BMW:2010xmi}. We consider the lattice data with $m_\pi^2\leq0.25\,\mathrm{GeV}^2$. Following Refs.~\cite{Guo:2015xva,Gao:2022xqz}, we include the physical masses $m_\eta=547.862\,\mathrm{MeV}$ and $m_{\eta^\prime}=957.78\,\mathrm{MeV}$, each with an assigned $1\%$ uncertainty. We also include the phenomenological constraints in Table~\ref{tab:fit_physical_parameters}, together with $F_\pi=(92.07\pm0.80)\,\mathrm{MeV}$ and $F_K=(110.10\pm2.10)\,\mathrm{MeV}$~\cite{ParticleDataGroup:2026mpi}.  We fit the mass observables as the masses squared, with $\sigma_{m_P^2}=2m_P\sigma_{m_P}$, and minimize
\begin{equation}
 \chi^2(\boldsymbol p)=\sum_i
 \frac{[O_i^{\mathrm{th}}(\boldsymbol p)-O_i^{\mathrm{in}}]^2}
      {\sigma_{i,\mathrm{eff}}^2(\boldsymbol p)},
 \label{eq:fit_chi2}
\end{equation}
where the sum includes all lattice and phenomenological inputs. For the BMW ratio data, errors in $x=m_\pi^2$ are included as $\sigma_{i,\mathrm{eff}}^2=\sigma_{i,y}^2+ [\partial_x(F_K/F_\pi)^{\mathrm{th}}(x_i)]^2\sigma_{i,x}^2$, while for the other inputs $\sigma_{i,\mathrm{eff}}=\sigma_i$. Throughout this analysis, we set $\mu=770\,\mathrm{MeV}$ and fix $M_0=820\,\mathrm{MeV}$~\cite{Gao:2022xqz,Gu:2018swy}. The five free parameters at NLO are $F_0$, $L_5$, $L_8$, $\Lambda_1$ and $\Lambda_2$. At NNLO, we additionally fit $L_4$, $L_6$, $L_7$, $L_{18}$, $L_{25}$ and $v_2^{(2)}$. The five $\mathcal{O}(p^6)$ couplings are constrained to the following two sets of relative values:
\begin{equation}
	(C_{12},C_{14},C_{17},C_{19},C_{31})
	=\alpha\,10^{-3}\,\mathrm{GeV}^{-2}
	\begin{cases}
		(-0.34,-0.87,0.17,-0.27,-0.46), & \mathrm{I},\\
		(-0.34,-0.83,0.01,-0.48,-0.63), & \mathrm{II},
	\end{cases}
	\label{eq:fit_ci_schemes}
\end{equation}
with a common normalization $\alpha$ fitted in each case. The two sets are taken from Eqs.~(3.6) and (3.5) of Ref.~\cite{Guo:2015xva}, respectively.\footnote{Our scenario I uses the $C_i$ inputs of Fit B $(F)$ 12P, and scenario II those of Fit A $(F)$ 12P, in Table~III of Ref.~\cite{Gu:2018swy}. These correspondences concern the prescriptions for $C_i$, but are not the full fitted results.} Thus, both NNLO fits contain twelve free parameters. 

\begin{table}[t]
	\centering
	\caption{Fitted LECs at $\mu=770\,\mathrm{MeV}$, with fixed $M_0=820\,\mathrm{MeV}$. The NNLO scenarios are defined in Eq.~\eqref{eq:fit_ci_schemes}. Errors are single-parameter profile intervals at $\Delta\chi^2=1$, with all other active fit parameters re-optimized. A dash denotes the case with the parameter absent at NLO. The sign convention for $v_2^{(2)}$ follows that of Eq.~\eqref{eq:NNLOp2}.}
	\label{tab:lattice_lecs}
    \setlength\tabcolsep{19pt}
	\begin{tabular}{cccc}
		\toprule
		Parameter & NLO & NNLO I & NNLO II \\
		\midrule
		$F_0\,[\mathrm{MeV}]$ & $94.04_{-0.40}^{+0.40}$ & $94.59_{-1.91}^{+1.94}$ & $91.48_{-2.01}^{+2.05}$ \\
		$10^3\times L_{4}$ & --- & $-0.651_{-0.089}^{+0.085}$ & $-0.478_{-0.089}^{+0.083}$ \\
		$10^3\times L_{5}$ & $1.530_{-0.022}^{+0.022}$ & $1.634_{-0.140}^{+0.139}$ & $1.104_{-0.148}^{+0.154}$ \\
		$10^3\times L_{6}$ & --- & $-0.229_{-0.054}^{+0.050}$ & $-0.248_{-0.051}^{+0.047}$ \\
		$10^3\times L_{7}$ & --- & $0.565_{-0.091}^{+0.095}$ & $0.185_{-0.139}^{+0.133}$ \\
		$10^3\times L_{8}$ & $0.734_{-0.018}^{+0.018}$ & $0.362_{-0.043}^{+0.045}$ & $0.342_{-0.058}^{+0.070}$ \\
		$10^3\times L_{18}$ & --- & $0.633_{-0.135}^{+0.136}$ & $0.049_{-0.154}^{+0.160}$ \\
		$10^3\times L_{25}$ & --- & $-0.177_{-0.069}^{+0.071}$ & $-0.200_{-0.072}^{+0.073}$ \\
		$\Lambda_1$ & $-0.181_{-0.018}^{+0.018}$ & $0.114_{-0.058}^{+0.060}$ & $0.233_{-0.068}^{+0.071}$ \\
		$\Lambda_2$ & $-0.038_{-0.030}^{+0.030}$ & $-0.302_{-0.122}^{+0.131}$ & $-0.537_{-0.144}^{+0.145}$ \\
		$10^3\times v_2^{(2)}$ & --- & $-12.860_{-10.154}^{+10.091}$ & $2.433_{-11.609}^{+12.145}$ \\
		$\alpha$ & --- & $0.089_{-0.123}^{+0.123}$ & $-0.460_{-0.140}^{+0.142}$ \\
		\midrule
		$\chi^2/\mathrm{dof}$ & $351.71/148=2.38$ & $294.30/141=2.09$ & $284.90/141=2.02$ \\
		\bottomrule
	\end{tabular}
\vspace{0.5cm}
\end{table}

The fitted parameters and the corresponding fit qualities are collected in Table~\ref{tab:lattice_lecs}. We can see that including NNLO contributions reduces $\chi^2/\mathrm{dof}$ from $2.38$ at NLO to $2.09$ and $2.02$ in scenarios I and II, respectively. The NNLO fits improve the description of $F_\pi$ and, most notably, $F_K/F_\pi$, although the contribution of $F_K$ to $\chi^2$ increases. Both NNLO fits give a smaller $L_8$ than in the NLO fit, a trend observed already in Ref.~\cite{Gu:2018swy}. The central values of $F_0$ are larger than those of the corresponding twelve-parameter fits performed in Ref.~\cite{Gu:2018swy}. The normalization $\alpha$ is consistent with zero in scenario I, while scenario II favors a negative value within the fit uncertainties quoted.

We first discuss the pion-mass dependence of the fitted observables. The fitted parameter errors, derived quantity intervals, and pointwise curve bands are obtained using a single-quantity profile-$\chi^2$ prescription with $\Delta\chi^2=1$~\cite{ParticleDataGroup:2026mpi,Cowan:2010js}. For a quantity $X(\boldsymbol p)$, we define
\begin{equation}
 \chi^2_{\mathrm{prof},X}(z)
 =\min_{\boldsymbol p:\,X(\boldsymbol p)=z}
   \chi^2(\boldsymbol p),
 \qquad
 \chi^2_{\mathrm{prof},X}(z)-\chi^2_{\min}\leq1.
 \label{eq:fit_physical_profile}
\end{equation}
The central value is then given by $X(\hat{\boldsymbol p})$. The original parameter bounds are considered, and the total masses are profiled as a whole to account for the parameter correlations. The uncertainties include only the fitted parameter errors and are not rescaled by $\chi^2/\mathrm{dof}$.

\begin{figure}[t]
	\centering
	\includegraphics[width=0.56\textwidth]{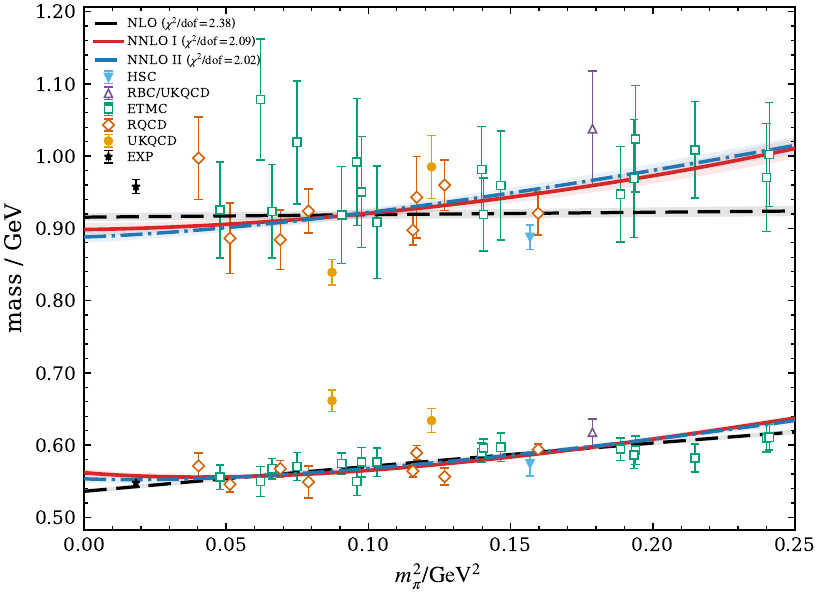}
	\caption{Pion-mass dependence of $m_\eta$ (lower) and $m_{\eta^\prime}$ (upper). Black dashed, red solid, and blue dash-dotted curves denote the results obtained at NLO, NNLO I, and NNLO II, respectively. Black stars indicate the physical-point constraints with the uncertainties assigned in the fit. The displayed masses are obtained from the square roots of the fitted masses squared.}
	\label{fig:lattice_masses}
\end{figure}

\begin{figure}[t]
	\centering
	\includegraphics[width=0.56\textwidth]{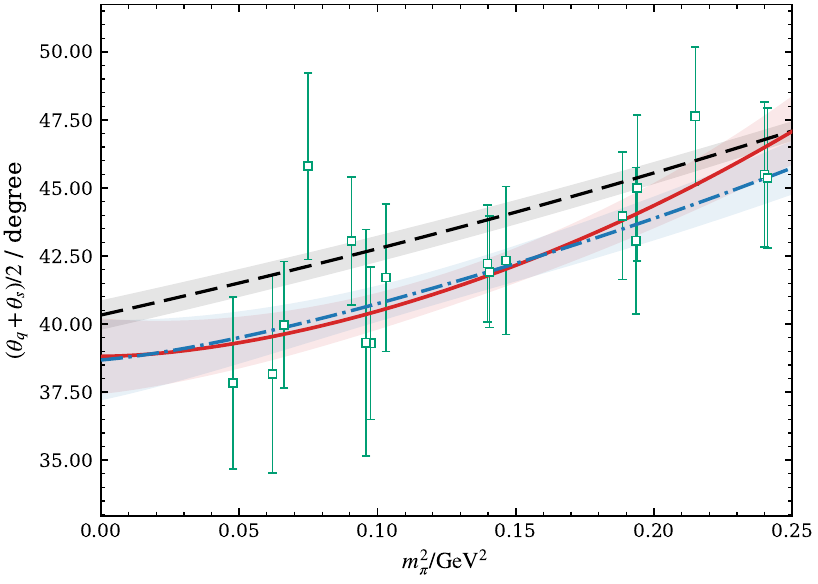}
	\caption{Pion-mass dependence of the averaged quark-flavor mixing angle $\bar\theta_{qs}=(\theta_q+\theta_s)/2$, compared with the ETMC data~\cite{Ottnad:2017bjt}. Shaded bands are pointwise $\Delta\chi^2=1$ profile intervals. The line styles are the same as in Fig.~\ref{fig:lattice_masses}.}
	\label{fig:lattice_mixing_angle}
\end{figure}

\begin{figure}[t]
	\centering
	\includegraphics[width=\textwidth]{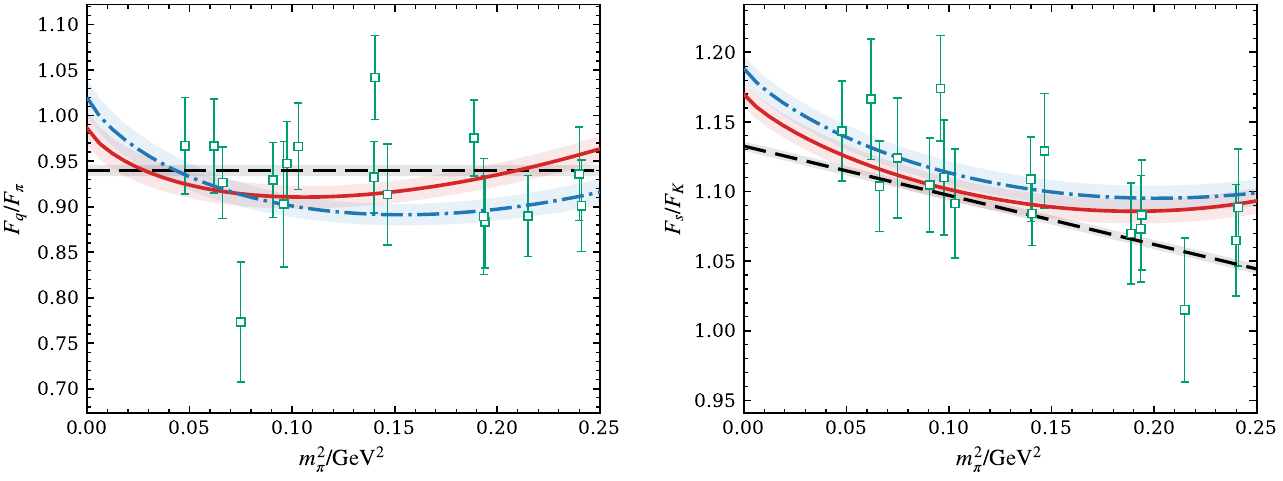}
	\caption{Pion-mass dependence of $F_q/F_\pi$ (left) and $F_s/F_K$ (right), compared with the ETMC data~\cite{Ottnad:2017bjt}. The line styles and shaded bands are the same as in Fig.~\ref{fig:lattice_mixing_angle}.}
	\label{fig:lattice_flavor_ratios}
\end{figure}

The fitted pion-mass dependence of $m_\eta$ and $m_{\eta^\prime}$ is compared with the lattice data in Fig.~\ref{fig:lattice_masses}. Here and in the following figures, black dashed, red solid, and blue dash-dotted curves denote the results obtained at NLO, NNLO I, and NNLO II, respectively. One can see that the two NNLO fits give similar pion-mass dependence for $m_\eta$ and $m_{\eta^\prime}$. The quark-flavor mixing-angle data are compared with the fitted average $\bar\theta_{qs}=(\theta_q+\theta_s)/2$ in Fig.~\ref{fig:lattice_mixing_angle}. We use the average to compare with the mixing angle reported by ETMC~\cite{Ottnad:2017bjt}, while keeping the two-angle parametrization in the theoretical expressions. The quark-flavor mixing observables and the singlet-octet phenomenological constraints probe  the same fitted LECs in two complementary bases. Complementary information on the $\eta-\eta^\prime$ system is also provided by the ratios $F_q/F_\pi$ and $F_s/F_K$, which are compared with the ETMC data~\cite{Ottnad:2017bjt} in Fig.~\ref{fig:lattice_flavor_ratios}. These two ratios constrain the decay constant sector in the same global fit, along with the mass and mixing observables.

\begin{figure}[t]
	\centering
	\includegraphics[width=\textwidth]{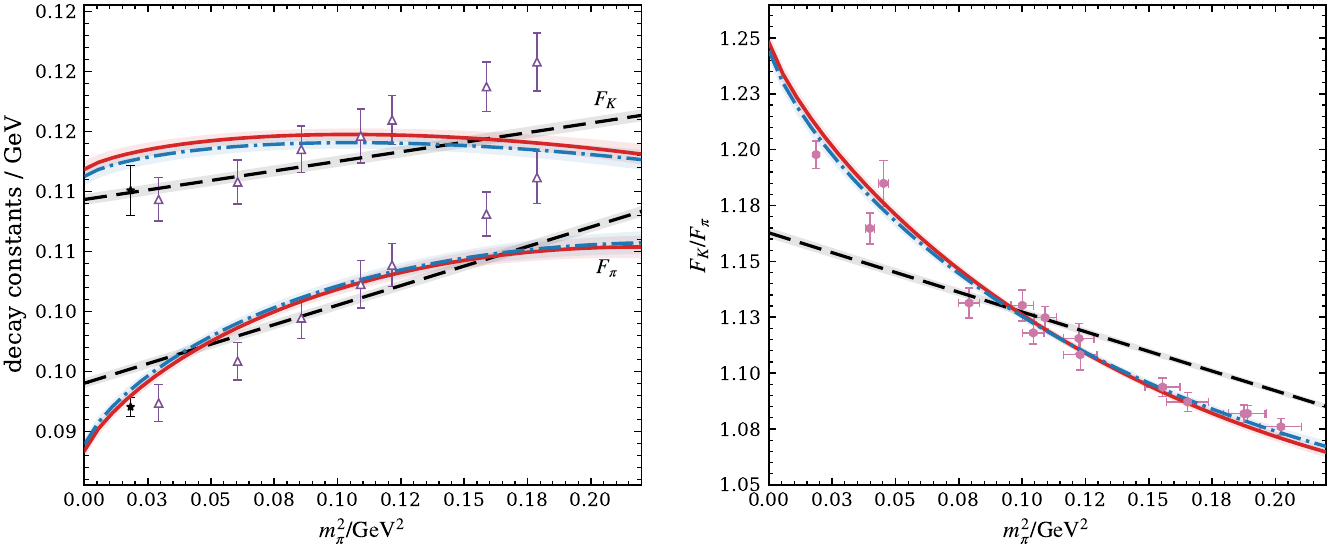}
	\caption{Pion-mass dependence of $F_\pi$ and $F_K$ (left) and $F_K/F_\pi$ (right), compared to the lattice data on decay  constants~\cite{RBC:2010qam,RBC:2012cbl} and their ratio~\cite{BMW:2010xmi}. The line styles are the same as in Fig.~\ref{fig:lattice_mixing_angle}. The ratio $F_K/F_\pi$ has been expanded to the required chiral order of the corresponding fits.}
	\label{fig:lattice_decays}
\end{figure}

\begin{figure}[t]
	\centering
	\includegraphics[width=0.56\textwidth]{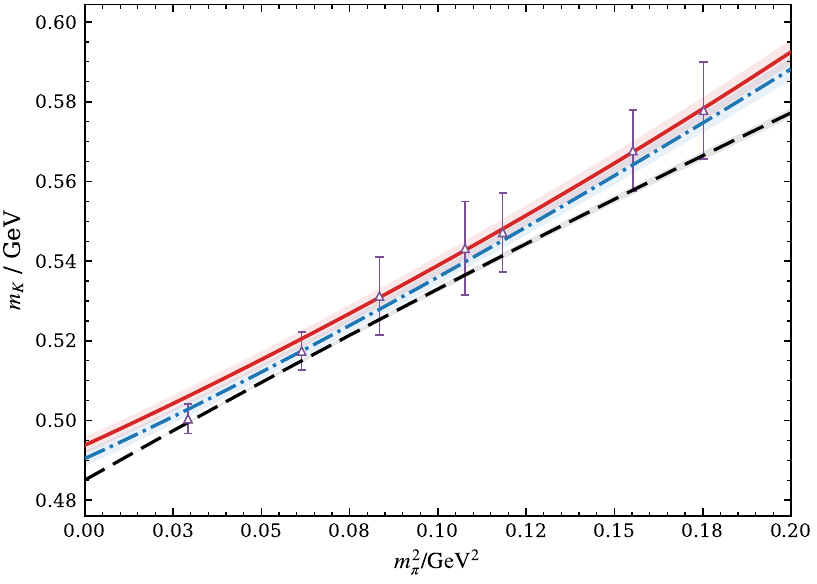}
	\caption{Pion-mass dependence of $m_K$, compared with the RBC/UKQCD
	data~\cite{RBC:2010qam,RBC:2012cbl}. The line styles are the same as in Fig.~\ref{fig:lattice_mixing_angle}.}
	\label{fig:lattice_kaon_mass}
\end{figure}

Table~\ref{tab:fit_physical_parameters} compares the phenomenological inputs with the results of the two NNLO fits. The fits favor smaller $F_8$ and larger $\theta_0$ than the corresponding central values of the phenomenological inputs. Figure~\ref{fig:lattice_decays} shows the pion-mass dependence of $F_\pi$, $F_K$ and $F_K/F_\pi$. Relative to the NLO fit, the $\chi^2$ contributions from $F_\pi$ and $F_K/F_\pi$ decrease, while that from $F_K$ increases. We also show in Fig.~\ref{fig:lattice_kaon_mass} the pion-mass dependence of $m_K$, compared to the RBC/UKQCD lattice data~\cite{RBC:2010qam,RBC:2012cbl}. As for the $\eta$ and $\eta^\prime$ masses shown in Fig.~\ref{fig:lattice_masses}, the kaon mass displayed is the square root of the calculated mass squared.

\begin{table}[t]
	\centering
	\caption{Phenomenological inputs as tabulated in Ref.~\cite{Gu:2018swy} and our NNLO fit results for the decay constants (in MeV), mixing angles (in degrees), and the quark-mass ratio. }
	\label{tab:fit_physical_parameters}
	\setlength{\tabcolsep}{19pt}
	\begin{tabular}{cccc}
		\toprule
		Observable & Inputs & NNLO I & NNLO II \\
		\midrule
		$\mathcal{F}_0$ & $118.10\pm16.50$ & $110.63_{-1.93}^{+1.92}$ & $107.19_{-1.65}^{+1.69}$ \\
		$F_8$ & $133.80\pm11.10$ & $110.31_{-0.94}^{+0.97}$ & $112.93_{-1.20}^{+1.22}$ \\
		$\theta_0$ & $-11.00\pm3.00$ & $0.30_{-1.74}^{+1.78}$ & $-3.33_{-1.96}^{+1.93}$ \\
		$\theta_8$ & $-26.70\pm5.40$ & $-22.55_{-1.80}^{+1.92}$ & $-23.91_{-2.07}^{+2.11}$ \\
		$m_s/\hat m$ & $27.50\pm3.00$ & $34.49_{-0.78}^{+0.78}$ & $29.43_{-1.78}^{+1.60}$ \\
		\bottomrule
	\end{tabular}
\vspace{0.5cm}
\end{table}

We now turn from the lattice mass dependence to the physical-point values and discuss the successive contributions to the masses squared. For each NNLO fit, we evaluate $m_K$, $m_\eta$, and $m_{\eta^\prime}$ at $m_\pi=135\,\mathrm{MeV}$ with the same fitted parameters used to generate the corresponding mass curves. To examine the relative sizes of the successive chiral contributions, we write the masses squared as
\begin{equation}
	m_P^2=\bar{m}_P^2+\Delta_P^{(1)}+\Delta_P^{(2)}.
	\label{eq:fit_mass_expansion}
\end{equation}
Here $\bar{m}_P^2$, $\Delta_P^{(1)}$ and $\Delta_P^{(2)}$ are the LO, NLO and NNLO terms evaluated using the parameters of the corresponding NNLO fit. The masses are obtained by taking the square root of their sum, without re-expanding the square root. The resulting physical-point meson masses are listed in Table~\ref{tab:fit_meson_masses}, with the three separate contributions given in Table~\ref{tab:fit_mass_expansion}. For $m_{\eta^\prime}^2$, the NLO and NNLO terms have opposite signs and partially cancel each other; for the NNLO scenario II, they amount to approximately $-70\%$ and $52\%$ of the LO mass squared, respectively. Both fits give similar values of $m_{\eta^\prime}$, below the physical mass of $957.78\,\mathrm{MeV}$.

\begin{table}[t]
	\centering
	\caption{Physical-point meson masses (in MeV), evaluated as the positive square root of Eq.~\eqref{eq:fit_mass_expansion}, using the parameters of the corresponding NNLO fit.}
	\label{tab:fit_meson_masses}
	\setlength{\tabcolsep}{20pt}
	\begin{tabular}{ccc}
		\toprule
		Observable & NNLO I & NNLO II \\
		\midrule
		$m_K$ & $501.36_{-2.02}^{+2.02}$ & $498.04_{-1.83}^{+1.89}$ \\
		$m_\eta$ & $557.48_{-4.40}^{+4.34}$ & $552.31_{-4.62}^{+4.56}$ \\
		$m_{\eta^\prime}$ & $900.03_{-8.23}^{+8.29}$ & $891.54_{-7.09}^{+7.06}$ \\
		\bottomrule
	\end{tabular}
\end{table}

\begin{table}[t]
	\centering
	\caption{LO, NLO and NNLO contributions to the meson masses squared (in $\mathrm{GeV}^2$) and $f_a^2m_a^2$ (in $10^{-6}\,\mathrm{GeV}^4$), evaluated using the parameters of the corresponding NNLO fit. Contributions at different chiral orders are correlated, and the axion entries use the LO physical-input construction, as specified in the text.}
	\label{tab:fit_mass_expansion}
	\begingroup
	\setlength{\tabcolsep}{22pt}
	\begin{tabular}{cccc}
		\toprule
		Observable & LO & NLO & NNLO \\
		\midrule
		\multicolumn{4}{c}{NNLO scenario I} \\
		$m_\pi^2$ & $0.01675_{-0.00029}^{+0.00030}$ & $-0.00027_{-0.00003}^{+0.00003}$ & $0.00175_{-0.00029}^{+0.00028}$ \\
		$m_K^2$ & $0.31113_{-0.00914}^{+0.00997}$ & $-0.07868_{-0.01495}^{+0.01340}$ & $0.01891_{-0.00645}^{+0.00658}$ \\
		$m_\eta^2$ & $0.28167_{-0.00474}^{+0.00501}$ & $0.00914_{-0.01480}^{+0.01386}$ & $0.01997_{-0.01201}^{+0.01269}$ \\
		$m_{\eta^\prime}^2$ & $1.01300_{-0.01354}^{+0.01493}$ & $-0.66244_{-0.08735}^{+0.08941}$ & $0.45949_{-0.08626}^{+0.08319}$ \\
		\addlinespace[3pt]
		$f_a^2m_a^2$ & $36.530_{-1.808}^{+1.897}$ & $1.327_{-0.328}^{+0.307}$ & $1.924_{-1.725}^{+1.627}$ \\
		\midrule
		\multicolumn{4}{c}{NNLO scenario II} \\
		$m_\pi^2$ & $0.01886_{-0.00078}^{+0.00084}$ & $-0.00013_{-0.00005}^{+0.00006}$ & $-0.00050_{-0.00089}^{+0.00082}$ \\
		$m_K^2$ & $0.28639_{-0.00831}^{+0.00781}$ & $-0.03288_{-0.01392}^{+0.01581}$ & $-0.00546_{-0.00983}^{+0.00838}$ \\
		$m_\eta^2$ & $0.26955_{-0.00449}^{+0.00408}$ & $0.04628_{-0.01687}^{+0.01771}$ & $-0.01079_{-0.01583}^{+0.01521}$ \\
		$m_{\eta^\prime}^2$ & $0.97564_{-0.01214}^{+0.01156}$ & $-0.68503_{-0.09139}^{+0.09462}$ & $0.50424_{-0.08937}^{+0.08652}$ \\
		\addlinespace[3pt]
		$f_a^2m_a^2$ & $37.227_{-1.741}^{+1.847}$ & $2.035_{-0.414}^{+0.446}$ & $0.104_{-1.952}^{+1.783}$ \\
		\bottomrule
	\end{tabular}
	\endgroup  
\vspace{0.5cm}    
\end{table}

We finally consider the QCD axion with a vanishing bare mass, $m_{a,0}=0$, and evaluate $m_a^2$ at LO in $1/f_a^2$. The physical pion and kaon masses include higher-order corrections, whereas the LO mixing matrix depends on the Lagrangian mass parameters $\bar{m}_\pi^2$ and $\bar{m}_K^2$. We therefore reconstruct these parameters from $m_\pi=135\,\mathrm{MeV}$ and $m_K=494.20\,\mathrm{MeV}$~\cite{ParticleDataGroup:2026mpi} by perturbatively inverting the pion and kaon mass relations through NNLO, using the fitted LECs. The resulting angle, obtained from Eq.~\eqref{eq:LO_theta}, is denoted by $\theta_{\mathrm{LO}}^{\mathrm{rec}}$ and takes the values $(-24.67_{-0.65}^{+0.62})^\circ$ (for NNLO scenario I) and $(-22.80_{-0.60}^{+0.65})^\circ$ (for NNLO scenario II). For comparison, the LO state along the lattice-fit trajectory at the physical pion point gives $\theta_{\mathrm{LO}}^{\mathrm{fit}}=(-24.69_{-0.65}^{+0.62})^\circ$ (for NNLO scenario I) and $(-22.80_{-0.60}^{+0.66})^\circ$ (for NNLO scenario II), using the same fitted LECs. It can be seen that the two constructions give nearly identical central values and profile intervals. The corresponding LO, NLO and NNLO contributions to the product $f_a^2m_a^2$ are also included in Table~\ref{tab:fit_mass_expansion}. The combined NLO and NNLO corrections to the axion mass squared amount to $8.9\%$ and $5.7\%$ of the LO contribution in NNLO scenarios I and II, respectively. Taking the positive square root of the summed contributions, we can then derive the axion mass
\begin{equation}
	m_a=\frac{10^{12}\,\mathrm{GeV}}{f_a} \times
	\begin{cases}
		6.307_{-0.039}^{+0.040}\,\mu\mathrm{eV}, & \mathrm{NNLO\ I},\\
		6.274_{-0.044}^{+0.043}\,\mu\mathrm{eV}, & \mathrm{NNLO\ II}.
	\end{cases}
	\label{eq:fit_axion_mass_result}
\end{equation}
It can be seen that the two $C_i$ prescriptions give close central values for the axion mass.

\section{Two-photon amplitudes and TFFs}
\label{sec:tff_amplitudes}

The odd-intrinsic-parity interactions introduced in Sec.~\ref{sec:lagrangian}, together with the field transformation derived in Sec.~\ref{sec:mixing}, determine the two-photon amplitudes of $\pi^0$, $\eta$, and $\eta^\prime$. We first give the TFFs in the original field basis and then describe their conversion to the physical TFFs. Throughout this calculation, the decay constant parameter is consistently chosen as $F_0$, as in the previous section.

\subsection{TFFs in the original field basis}
\label{subsec:tff_bare_vertices}

In the original meson-axion basis $\left(\pi^0, \eta_8, \eta_0, a\right)^{T}$, we write the two-photon amplitudes as
\begin{equation}
 \mathcal{M}_b(q_1,q_2)
 =-i e^2\mathcal{G}_b(q_1^2,q_2^2)
 \epsilon_{\mu\nu\alpha\beta}
 \varepsilon_1^{*\mu}\varepsilon_2^{*\nu}q_1^\alpha q_2^\beta,
 \qquad b=\pi^0, \eta_8, \eta_0, a,
 \label{eq:tff_bare_amplitude}
\end{equation}
where $\mathcal{G}_b(q_1^2,q_2^2)$ is the TFF, and $q_{1,2}$ and $\varepsilon_{1,2}$ denote the photon momenta and polarization vectors, respectively. Either photon can be virtual, and the meson momentum is given by $p=q_1+q_2$. In the field order specified above, the WZW term for $N_C=3$ gives
\begin{equation}
 \boldsymbol{\mathcal{G}}^{(\delta=1)}
 =\frac{1}{4\pi^2F_0}\,
 \left(1, 1/\sqrt3, 2\sqrt{2/3}, 0\right)^{T}.
 \label{eq:tff_bare_lo}
\end{equation}
The tree-level TFFs obtained from Eqs.~\eqref{eq:WZW}--\eqref{eq:oddNNLOp6}, expanded up to first order in $\epsilon$, read
\begin{align}
 \mathcal{G}_{\pi^0}^{\mathrm{tree}}
 &=\frac{1}{4\pi^2F_0}\biggl[1
 -\frac{1024\pi^2}{9}\left(3\bar{m}_\pi^2+5\epsilon\right)L_8^{6,\epsilon}-\frac{512\pi^2}{3}\left(q_1^2+q_2^2\right)L_{19}^{6,\epsilon}
 -\frac{4096\pi^2}{3}\epsilon L_9^{6,\epsilon}\biggr],
 \label{eq:tff_bare_pi_tree}\\[0.15cm]
 \mathcal{G}_{\eta_8}^{\mathrm{tree}}
 &=\frac{1}{4\sqrt3\pi^2F_0}\biggl[1
 +\frac{1024\pi^2}{9}\left(4\bar{m}_K^2-7\bar{m}_\pi^2-3\epsilon\right)L_8^{6,\epsilon}
 -\frac{512\pi^2}{3}\left(q_1^2+q_2^2\right)L_{19}^{6,\epsilon}\nonumber\\
 & \hspace{2.4cm} +\frac{8192\pi^2}{3}\left(\bar{m}_K^2-\bar{m}_\pi^2\right)L_9^{6,\epsilon}\biggr],
 \label{eq:tff_bare_eta8_tree}\\[0.15cm]
 \mathcal{G}_{\eta_0}^{\mathrm{tree}}
 &=\frac{1}{\sqrt6\pi^2F_0}\biggl[1
 -\frac{512\pi^2}{9}\left(2\bar{m}_K^2+4\bar{m}_\pi^2+3\epsilon\right)L_8^{6,\epsilon}
 -16\pi^2\left(\tilde L_2+2\tilde L_3\right)\nonumber\\
 & \hspace{2.2cm} -\frac{512\pi^2}{3}\left(q_1^2+q_2^2\right)L_{19}^{6,\epsilon}-\frac{1024\pi^2}{3}\left(2\bar{m}_K^2+\bar{m}_\pi^2\right)L_9^{6,\epsilon}\nonumber\\
 & \hspace{2.2cm} +32\pi^2\left(q_1^2+q_2^2\right)L_{239}-\frac{128\pi^2}{3}\left(2\bar{m}_K^2+4\bar{m}_\pi^2+3\epsilon\right)\Lambda_{442}\biggr],
 \label{eq:tff_bare_eta0_tree}\\[0.15cm]
 \mathcal{G}_a^{\mathrm{tree}}
 &=-\frac{8}{3f_a}\left(\tilde L_2+2\tilde L_3\right)
 -\frac{64}{9f_a}\left(2\bar{m}_K^2+4\bar{m}_\pi^2+3\epsilon\right)\Lambda_{442}.
 \label{eq:tff_bare_axion_tree}
\end{align}
Notice that the terms proportional to $L_8^{6,\epsilon}$, $L_{19}^{6,\epsilon}$, and $(\tilde{L}_2+2\tilde{L}_3)$ give the NLO ($\delta=2$) contributions and are collected in $\boldsymbol{\mathcal{G}}^{(\delta=2)}$, while those proportional to $L_9^{6,\epsilon}$, $L_{239}$, and $\Lambda_{442}$ denote the NNLO ($\delta=3$) local contributions. The direct axion contribution starts at NLO, and its LO physical two-photon amplitude is generated by axion-meson mixing. The explicit NNLO local contributions displayed here arise from the $\mathcal{O}(p^6)$ operators of Eq.~\eqref{eq:oddNNLOp6}. The additional $\mathcal{O}(N_Cp^8)$ terms also contribute at NNLO in the $\delta$ expansion. However, in the absence of sufficiently independent constraints on the corresponding LECs, we neglect these contributions here. Our fits are performed using the TFF expressions derived from the local operators given above, as well as the one-loop diagrams. Including the external-field loop normalization, the one-loop contributions are given, respectively, as
\begin{align}
 \mathcal{G}_{\pi^0}^{\mathrm{loop}}
 &=\frac{1}{1152\pi^4F_0^3}\biggl\{
 3\sum_{i=1}^{2}\sum_{M=\pi,K}
 \left(q_i^2-4m_M^2\right) B_0(q_i^2;m_M^2,m_M^2)
 \nonumber\\
 & \hspace{2.5cm} +15A_0(m_K^2)+6A_0(m_\pi^2)
 +4\big[q_1^2+q_2^2-6(m_K^2+m_\pi^2)\big]\biggr\}, \\[0.15cm]
 \mathcal{G}_{\eta_8}^{\mathrm{loop}}
 &=\frac{1}{1152\sqrt3\pi^4F_0^3}\biggl\{
 3\sum_{i=1}^{2}\sum_{M=\pi,K}
 (q_i^2-4m_M^2)B_0(q_i^2;m_M^2,m_M^2)
 \nonumber\\
 &\hspace{3.0cm} -3A_0(m_K^2)+24A_0(m_\pi^2)
 +4\big[q_1^2+q_2^2-6(m_K^2+m_\pi^2)\big]\biggr\}, \\[0.15cm]
 \mathcal{G}_{\eta_0}^{\mathrm{loop}}
 &=\frac{1}{576\sqrt6\pi^4F_0^3}\biggl\{
 3\sum_{i=1}^{2}\sum_{M=\pi,K}
 (q_i^2-4m_M^2)B_0(q_i^2;m_M^2,m_M^2)
 \nonumber\\
 &\hspace{2.8cm} +24A_0(m_K^2)+24A_0(m_\pi^2)
 +4\big[q_1^2+q_2^2-6(m_K^2+m_\pi^2)\big]\biggr\}, \\[0.15cm]
 \mathcal{G}_a^{\mathrm{loop}} &=0.
 \label{eq:tff_bare_loops}
\end{align}
Here $A_0$ and $B_0$ are the finite scalar one- and two-point loop functions in the convention of Ref.~\cite{Bickert:2020kbn}. However, in contrast to Ref.~\cite{Bickert:2020kbn}, we use the decay constant $F_0$ and do not include the correction to the decay constant resulting from re-expressing the LO amplitudes in terms of $F_\pi$. In these explicit loop functions, charged and neutral kaons are assigned a common mass $m_K$, neglecting corrections induced by the strong-isospin-breaking mass splitting. 

\subsection{Construction of the physical amplitudes}
\label{subsec:tff_physical_amplitudes}

Let $R_{\mathrm{LO}}$ denote the LO transformation from the basis $\left(\pi^0, \eta_8, \eta_0, a\right)^{T}$ to $\eta_A=\left(\bar\pi^0, \bar\eta, \bar\eta^\prime, \bar{a}\right)^{T}$. Combining Eqs.~\eqref{eq:LO_eta_rotation} and \eqref{eq:LO_four_state_rotation}, the full backward transformation is then given by
\begin{equation}
 \left(\pi^0, \eta_8, \eta_0, a\right)^{T}
 =\mathcal{T}\eta_P,
 \qquad
 \mathcal{T}
 =R_{\mathrm{LO}}^T
 \left(\mathds{1}+\frac{1}{2}\mathcal{C}_A\Box\right)
 \sqrt Z^{-1}O^T
 =\mathcal{T}^{(0)}+\mathcal{T}^{(1)}+\mathcal{T}^{(2)}.
 \label{eq:tff_backward_matrix}
\end{equation}
This is exactly Eq.~\eqref{eq:full_backward_transformation} but preceded by the inverse LO rotation. Since $\mathcal{C}_A$ starts at NNLO, its contribution can be evaluated with the LO masses at the considered order. In terms of the matrices $D^{(n)}$ and $\Omega^{(n)}$ already defined in Sec.~\ref{sec:mixing}, we have 
\begin{align}
 \mathcal{T}^{(0)} &= R_{\mathrm{LO}}^T,\qquad
 \mathcal{T}^{(1)} = R_{\mathrm{LO}}^T \big[D^{(1)}-\Omega^{(1)}\big],\nonumber\\[0.10cm]
 \mathcal{T}^{(2)} &= R_{\mathrm{LO}}^T\big[ D^{(2)}+(D^{(1)})^2-D^{(1)}\Omega^{(1)}-\Omega^{(2)} 
 +\tfrac12(\Omega^{(1)})^2-\tfrac12\mathcal{C}_A\bar{\mathcal{M}}^{\,2} \big].
 \label{eq:tff_backward_orders}
\end{align}
The matrix entries follow from Eqs.~\eqref{eq:d1_general}, \eqref{eq:d2_general}, \eqref{eq:omega1_general} and \eqref{eq:omega2_general}, including the normalization, mass and mixing corrections from the even-parity sector.

The one-loop TFFs in Eq.~\eqref{eq:tff_bare_loops} already include the external-field loop normalization. We therefore denote by $\mathcal{T}_{\mathrm{rem}}^{(2)}$ the matrix $\mathcal{T}^{(2)}$ with this normalization contribution omitted, while keeping the loop-induced mass and mixing corrections. Collecting the physical TFFs $F_{P\gamma^*\gamma^*}(q_1^2,q_2^2)$ in a vector $\boldsymbol F$ with the field order given in Eq.~\eqref{eq:physical_fields}, we have
\begin{align}
 \boldsymbol F^{\mathrm{LO}}
 &=\mathcal{T}^{(0)T}\boldsymbol{\mathcal{G}}^{(\delta=1)},\nonumber\\[0.10cm]
 \boldsymbol F^{\mathrm{NLO}}
 &=\mathcal{T}^{(0)T}\boldsymbol{\mathcal{G}}^{(\delta=2)}
 +\mathcal{T}^{(1)T}\boldsymbol{\mathcal{G}}^{(\delta=1)},\nonumber\\[0.10cm]
 \boldsymbol F^{\mathrm{NNLO}}
 &=\mathcal{T}^{(0)T}\boldsymbol{\mathcal{G}}^{(\delta=3)}
 +\mathcal{T}^{(1)T}\boldsymbol{\mathcal{G}}^{(\delta=2)}
 +\mathcal{T}_{\mathrm{rem}}^{(2)T}\boldsymbol{\mathcal{G}}^{(\delta=1)},
 \label{eq:tff_physical_orders}
\end{align}
where the superscripts LO, NLO and NNLO denote the individual contributions, and their sum gives the physical TFFs through NNLO. Here $\boldsymbol{\mathcal{G}}^{(\delta=3)}$ contains the NNLO local and loop contributions. The NNLO terms induced by re-expressing the NLO tree TFFs in terms of the physical masses are also included in $\boldsymbol{\mathcal G}^{(\delta=3)}$. The field transformation $\mathcal T$ uses the same mass re-expression convention. The products in Eq.~\eqref{eq:tff_physical_orders} are truncated consistently in $\delta$, in $\epsilon$, and in $1/f_a$, while keeping the mixed $\mathcal{O}(\epsilon/f_a)$ terms. After combining the vertices with the field normalization, mass expansion, and mixing corrections, explicit expressions of the resulting physical tree amplitudes become very lengthy. We therefore define them using the matrix relations above instead of writing out their full expressions.

For $P=\pi^0, \eta, \eta^\prime, a$, the singly virtual TFF is defined by $F_{P\gamma^*\gamma}(q^2)=F_{P\gamma^*\gamma^*}(q^2,0)$, and its normalized form by
\begin{equation}
 \widehat F_P(q^2)=\frac{F_{P\gamma^*\gamma}(q^2)}{F_{P\gamma^*\gamma}(0)}.
 \label{eq:tff_normalized_definition}
\end{equation}
For real photons, the amplitude convention in Eq.~\eqref{eq:tff_bare_amplitude} gives the two-photon decay width
\begin{equation}
 \Gamma(P\to\gamma\gamma)
 =\frac{\pi\alpha_{\mathrm{em}}^2m_P^3}{4}
 \left|F_{P\gamma^*\gamma}(0)\right|^2,
 \label{eq:tff_width_definition}
\end{equation}
where $\alpha_{\mathrm{em}}=e^2/4\pi$ is the fine-structure constant.

\subsection{Fits to the two-photon data}
\label{subsec:tff_fit_results}

We fit the squared magnitudes of the normalized TFFs $|\widehat F_P(q^2)|^2$ and the two-photon decay widths $\Gamma(P\to\gamma\gamma)$ to the available data for $P=\pi^0$, $\eta$, and $\eta^\prime$. These observables are constructed from the physical amplitudes through NNLO, with the even-parity parameters fixed at the NNLO-I and NNLO-II solutions in Table~\ref{tab:lattice_lecs}. The six odd-intrinsic-parity fit parameters are $L_8^{6,\epsilon}$, $L_{19}^{6,\epsilon}$, $\tilde{L}_2+2\tilde L_3$, $L_9^{6,\epsilon}$, $L_{239}$ and $\Lambda_{442}$. For each input set, we perform an isospin-symmetric fit ($\epsilon=0$) and a fit including the first-order isospin breaking, with $\epsilon_{\mathrm{phys}}=-5.1608\times10^{-3}\,\mathrm{GeV}^2$. We construct the fit observables from the NNLO amplitudes, retain the resulting ratios and squared moduli without re-expanding them in $\delta$, and keep terms through first order in $\epsilon$.

The fit includes the timelike $\pi^0$ TFF data from A2~\cite{A2:2016sjm,A2:2025srw} and NA62~\cite{NA62:2016zfg}, the timelike $\eta$ TFF data from A2~\cite{Adlarson:2016hpp,Berghauser:2011zz,A2:2013wad} and NA60~\cite{NA60:2009una,NA60:2016nad}, as well as the spacelike and timelike $\eta^\prime$ TFF data from L3~\cite{L3:1997ocz} and BESIII~\cite{BESIII:2015zpz,BESIII:2026bks}, together with the three two-photon decay widths in Table~\ref{tab:tff_two_photon_widths}. During the fit, we use only the $\pi^0$ data in the Dalitz region, the $\eta$ data with $q^2\leq (0.47\,\mathrm{GeV})^2$, and the $\eta^\prime$ data with $|q^2|\leq 0.40\,\mathrm{GeV}^2$. We fit the experimental inputs using a diagonal error matrix, ignoring correlations between overlapping A2 measurements, and profile the NA62 normalization using its statistical uncertainties. The singlet couplings are strongly correlated with each other and only weakly constrained by the available data. We therefore impose zero-centered Gaussian naturalness priors, with widths motivated by the NDA in $U(3)$ ChPT~\cite{Georgi:1992dw}, and minimize
\begin{equation}
 \chi^2_{\mathrm{tot}}(\boldsymbol p)
 =\chi^2_{\mathrm{data}}(\boldsymbol p)
 +\underbrace{\sum_{j=1}^{6}
 \left(\frac{p_j}{\sigma_j^{\mathrm{NDA}}}\right)^2}_{\chi^2_{\mathrm{NDA}}},
 \qquad
 \sigma_j^{\mathrm{NDA}}=
 \begin{cases}
 (16\pi^2)^{-1}, & p_j=\tilde L_2+2\tilde L_3,\\
 (16\pi^2\Lambda_\chi^2)^{-1}, & \text{otherwise}.
 \end{cases}
 \label{eq:tff_fit_nda}
\end{equation}
Here the fit-parameter vector is $\boldsymbol p=(L_8^{6,\epsilon}, L_{19}^{6,\epsilon},
\tilde L_2+2\tilde L_3, L_9^{6,\epsilon}, L_{239}, \Lambda_{442})$. We use $\Lambda_\chi=4\pi F_\pi$ with $F_\pi=92.28\,\mathrm{MeV}$ as the common NDA reference scale for both input sets. The same $\Delta\chi^2=1$ profile prescription as in Eq.~\eqref{eq:fit_physical_profile} is applied to $\chi^2_{\mathrm{tot}}$ when determining uncertainties for both the fitted odd-intrinsic-parity couplings and the derived TFFs, decay widths and axion observables.

\begin{table}[t]
	\centering
	\caption{Odd-intrinsic-parity fit parameters and statistics from the four NDA-constrained fits. All couplings are scaled by $10^3$; $\tilde L_2+2\tilde L_3$ is dimensionless and the other five are in $\mathrm{GeV}^{-2}$. The quoted dof is the nominal augmented count.}\label{tab:tff_fit_lecs}
\setlength{\tabcolsep}{5pt}
\begin{tabular}{lcccc}
			\toprule
			& \multicolumn{2}{c}{Input I}
			& \multicolumn{2}{c}{Input II}\\
			\cmidrule(lr){2-3}\cmidrule(lr){4-5}
			Parameter & $\epsilon=0$ & $\epsilon=\epsilon_{\mathrm{phys}}$
			& $\epsilon=0$ & $\epsilon=\epsilon_{\mathrm{phys}}$\\
			\midrule
$10^3L_8^{6,\epsilon}$ & $-0.305_{-0.125}^{+0.126}$ & $-0.188_{-0.175}^{+0.176}$ & $-0.321_{-0.122}^{+0.122}$ & $-0.230_{-0.225}^{+0.224}$ \\
$10^3L_{19}^{6,\epsilon}$ & $-1.448_{-0.052}^{+0.052}$ & $-1.450_{-0.052}^{+0.052}$ & $-1.284_{-0.044}^{+0.044}$ & $-1.289_{-0.044}^{+0.044}$ \\
$10^3(\tilde L_2+2\tilde L_3)$ & $0.350_{-5.066}^{+5.066}$ & $0.441_{-4.881}^{+4.886}$ & $0.208_{-5.038}^{+5.038}$ & $0.172_{-5.018}^{+5.019}$ \\
$10^3L_9^{6,\epsilon}$ & $-0.003_{-0.022}^{+0.022}$ & $-0.021_{-0.026}^{+0.026}$ & $0.015_{-0.031}^{+0.031}$ & $0.003_{-0.024}^{+0.024}$ \\
$10^3L_{239}$ & $-3.724_{-0.259}^{+0.260}$ & $-3.725_{-0.260}^{+0.261}$ & $-2.633_{-0.206}^{+0.207}$ & $-2.651_{-0.207}^{+0.208}$ \\
$10^3\Lambda_{442}$ & $0.346_{-2.828}^{+2.828}$ & $0.325_{-2.794}^{+2.790}$ & $0.203_{-2.853}^{+2.853}$ & $0.220_{-2.908}^{+2.906}$ \\
	\midrule
$\chi^2_{\mathrm{data}}$ & $237.30$ & $244.46$ & $198.63$ & $202.88$ \\
$\chi^2_{\mathrm{NDA}}$ & $0.73$ & $0.73$ & $0.39$ & $0.40$ \\
$\chi^2_{\mathrm{tot}}/\mathrm{dof}$ & $238.03/173=1.38$ & $245.19/173=1.42$ & $199.03/173=1.15$ & $203.27/173=1.17$ \\
\bottomrule
\end{tabular}
\end{table}

Table~\ref{tab:tff_fit_lecs} summarizes the six odd-intrinsic-parity fit parameters and fit qualities from joint fits to the normalized TFFs and the two-photon decay widths. The four columns compare the inputs I and II in the isospin limit and with the first-order isospin breaking. The NDA priors constrain the weakly determined parameter combinations, and all fitted central values lie within the adopted naturalness scales ($\chi^2_{\mathrm{NDA}}<1$). We also find that the isospin-breaking shifts are within the uncertainties of those obtained in the isospin limit. Input II yields a lower $\chi^2_{\mathrm{data}}$ under both isospin treatments, while the couplings $L_{19}^{6,\epsilon}$ and $L_{239}$ are more sensitive to the choice of inputs.

The two-photon decay widths constrain the absolute TFF normalizations, complementing the normalized TFF data that constrain the momentum dependence. To assess the absolute TFF normalizations, we evaluate the two-photon decay widths of $\pi^0$, $\eta$, and $\eta^\prime$ using Eq.~\eqref{eq:tff_width_definition}. Table~\ref{tab:tff_two_photon_widths} compares the four fit results and their profile intervals with the experimental measurements~\cite{ParticleDataGroup:2026mpi}. We can see that the fitted $\pi^0$ and $\eta^\prime$ decay widths are close to the experimental inputs, whereas the $\eta$ decay width is underestimated in both input sets, with set II giving a closer value. 

\begin{table}[t]
	\centering
	\caption{Two-photon widths from the obtained NNLO amplitudes. The experimental inputs are taken from the Particle Data Group~\cite{ParticleDataGroup:2026mpi}. The $\pi^0$ partial width is obtained from the measured lifetime and
	the two-photon branching fraction.}
\label{tab:tff_two_photon_widths}
\setlength{\tabcolsep}{22pt}
\begin{tabular}{lccc}
\toprule
Fit & $\Gamma_{\pi^0\gamma\gamma}\,[\mathrm{eV}]$
& $\Gamma_{\eta\gamma\gamma}\,[\mathrm{keV}]$
& $\Gamma_{\eta^\prime\gamma\gamma}\,[\mathrm{keV}]$\\
\midrule
$\mathrm{I},\ \epsilon=0$ & $7.846_{-0.117}^{+0.117}$ & $0.433_{-0.017}^{+0.017}$ & $4.462_{-0.138}^{+0.138}$ \\
$\mathrm{I},\ \epsilon=\epsilon_{\mathrm{phys}}$ & $7.852_{-0.117}^{+0.117}$ & $0.429_{-0.017}^{+0.017}$ & $4.467_{-0.138}^{+0.138}$ \\
$\mathrm{II},\ \epsilon=0$ & $7.816_{-0.117}^{+0.117}$ & $0.460_{-0.017}^{+0.017}$ & $4.413_{-0.139}^{+0.139}$ \\
$\mathrm{II},\ \epsilon=\epsilon_{\mathrm{phys}}$ & $7.820_{-0.117}^{+0.117}$ & $0.458_{-0.017}^{+0.017}$ & $4.415_{-0.139}^{+0.139}$ \\
\midrule
Experimental inputs & $7.716\pm0.119$ & $0.515\pm0.018$ & $4.340\pm0.140$\\
\bottomrule
\end{tabular}
\end{table}

\begin{figure}[t]
    \centering
	\includegraphics[width=0.56\textwidth]{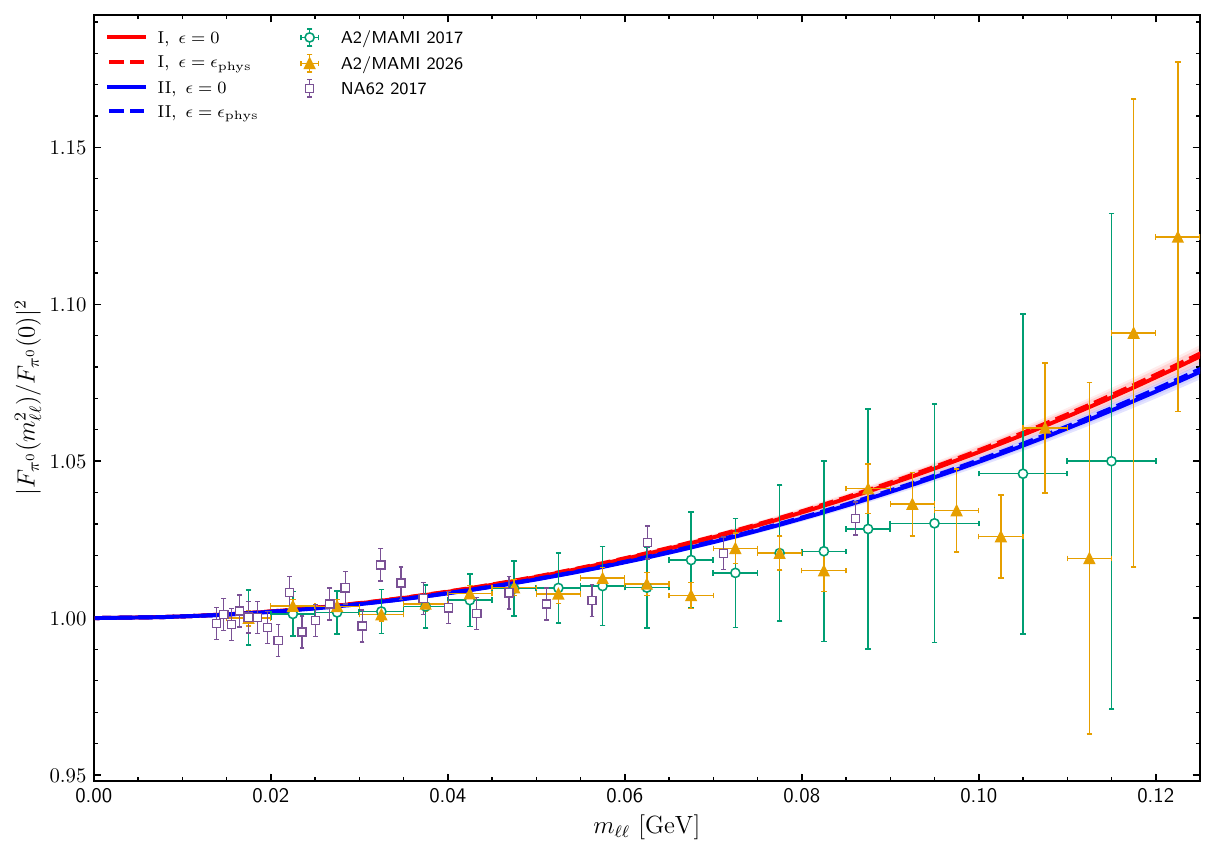}
	\caption{Normalized timelike $\pi^0$ TFF compared with the A2~\cite{A2:2016sjm,A2:2025srw} and NA62~\cite{NA62:2016zfg} data. Red (blue) curves use the input I (II), and solid (dashed) curves denote the case with $\epsilon=0$ ($\epsilon=\epsilon_{\mathrm{phys}}$). The bands show the resulting pointwise $\Delta\chi^2_{\mathrm{tot}}=1$ profile intervals.}
	\label{fig:tff_pi0}
\end{figure}

\begin{figure}[t]
 \centering
 \includegraphics[width=0.56\textwidth]{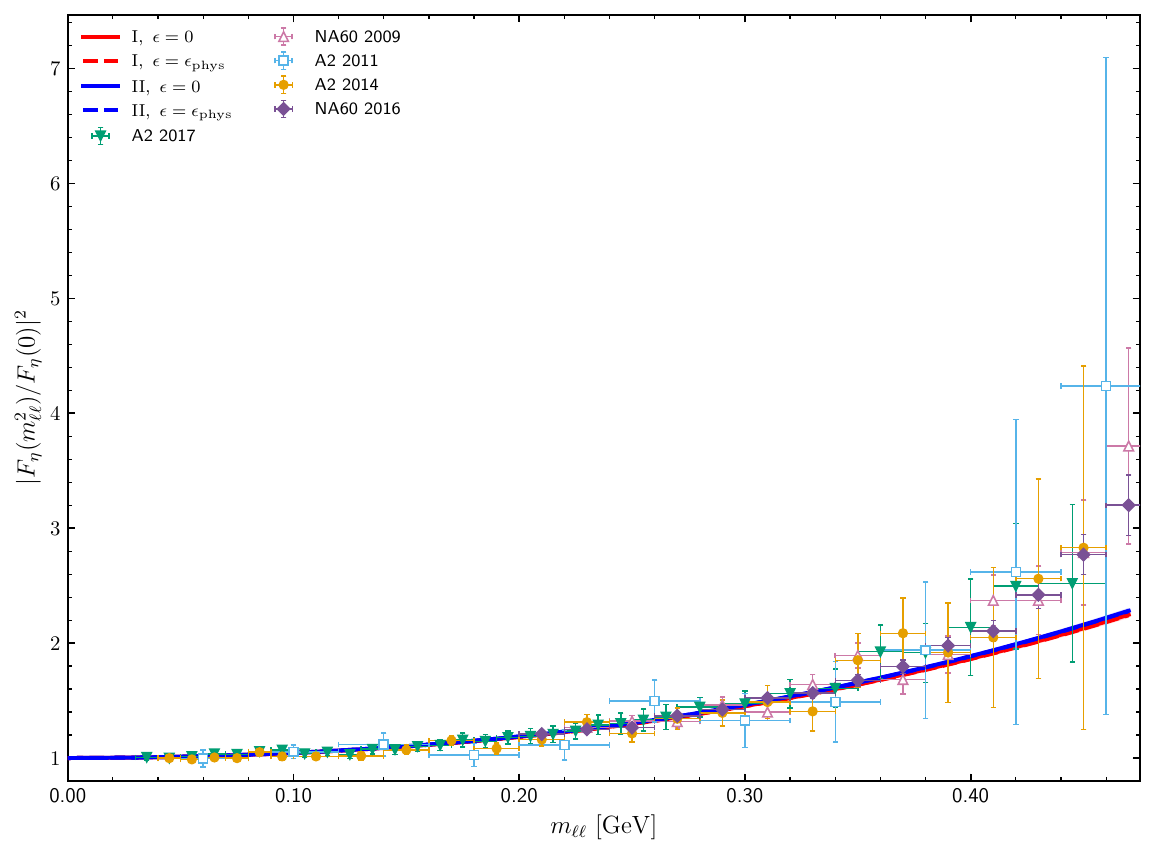}
 \caption{Normalized timelike $\eta$ TFF compared with the selected A2~\cite{Adlarson:2016hpp,Berghauser:2011zz,A2:2013wad} and
 NA60~\cite{NA60:2009una,NA60:2016nad} data for $m_{\ell\ell}\leq 0.47\,\mathrm{GeV}$. The line styles are the same as in Fig.~\ref{fig:tff_pi0}.}
 \label{fig:tff_eta}
\end{figure}

\begin{figure}[t]
 \centering
 \includegraphics[width=0.56\textwidth]{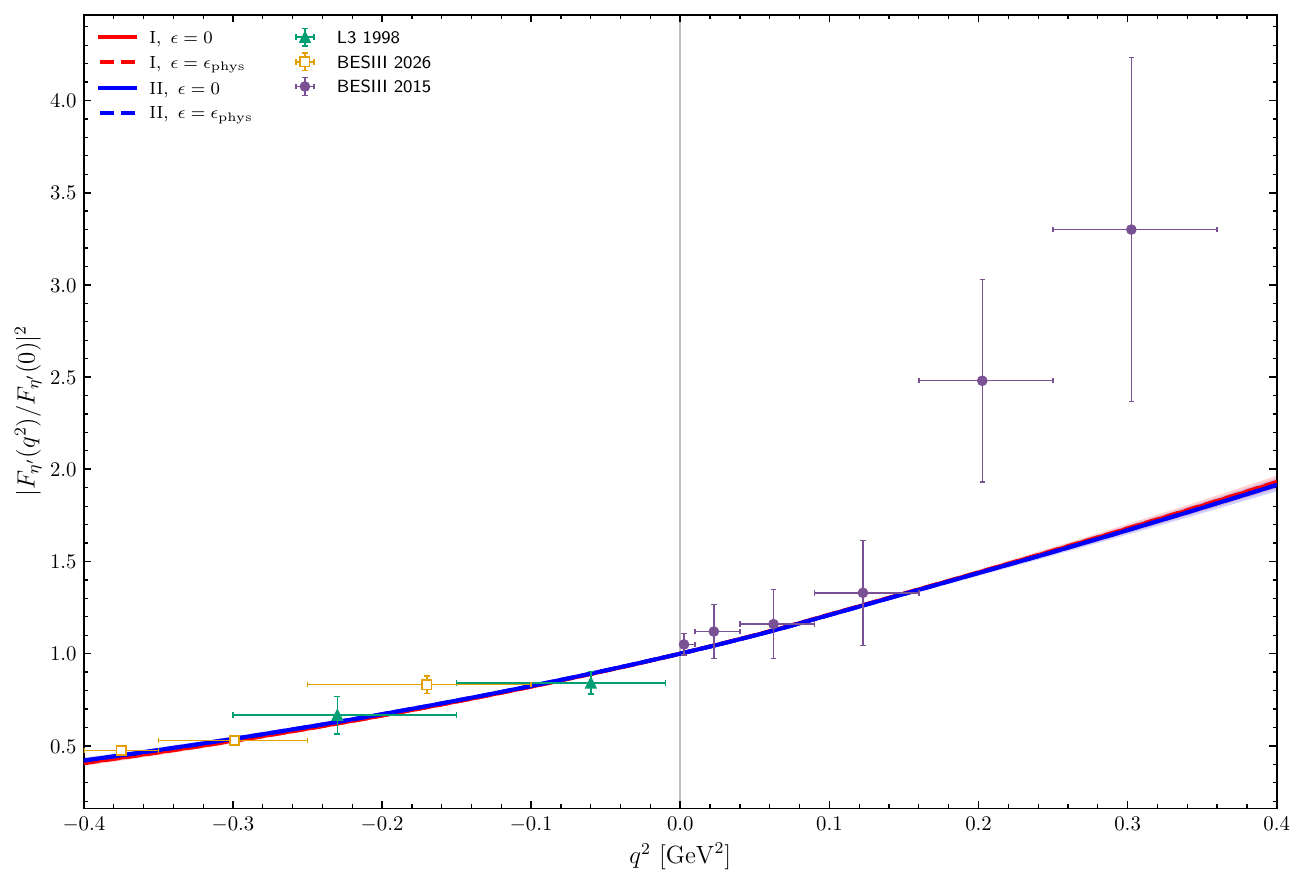}
 \caption{Normalized $\eta^\prime$ TFF in the spacelike and timelike regions, compared with L3~\cite{L3:1997ocz} and
 BESIII~\cite{BESIII:2015zpz,BESIII:2026bks} data for $|q^2|\leq0.40\,\mathrm{GeV}^2$. The line styles are the same as in Fig.~\ref{fig:tff_pi0}.}
 \label{fig:tff_etap}
\end{figure}

Figures~\ref{fig:tff_pi0}--\ref{fig:tff_etap} compare the normalized TFFs with the available low-energy data. Their dependence on the different input sets is estimated at the percent level, while the isospin-breaking shifts remain below $0.3\%$ over the plotted ranges. To be specific, the normalized timelike $\pi^0$ TFF is compared with the Dalitz-decay data in Fig.~\ref{fig:tff_pi0}, which shows that the curves nearly coincide, indicating small input and isospin-breaking dependence. Comparing the normalized $\eta$ TFF with the timelike data up to $m_{\ell\ell}=0.47\,\mathrm{GeV}$, we can see from Fig.~\ref{fig:tff_eta} that the two input sets, while coinciding with each other, give slightly different slopes than the data, with several points near the upper end of the fit window lying above both curves. Figure~\ref{fig:tff_etap} compares the normalized $\eta^\prime$ TFF with the spacelike and timelike data. The two input sets give similar shapes, and the highest timelike points lie above the fitted curves.

\subsection{QCD-induced axion-photon coupling}
\label{subsec:axion_photon_results}

The fitted TFFs and axion-meson mixing relations determine in turn the QCD-induced axion-photon coupling. Using the normalization of Ref.~\cite{Gao:2022xqz}, we have
\begin{align}
  g_{a\gamma\gamma}
 =\frac{\alpha_{\mathrm{em}}}{2\pi f_a}
 \left(\frac{E}{N}+C_{a\gamma}^{\mathrm{QCD}}\right), \qquad
 g_{a\gamma\gamma}^{\mathrm{QCD}}
 =e^2 F_{a\gamma^*\gamma}(0)
 =\frac{\alpha_{\mathrm{em}}}{2\pi f_a}
 C_{a\gamma}^{\mathrm{QCD}},
 \label{eq:axion_photon_coupling}
\end{align}
where 
\begin{equation}
    C_{a\gamma}^{\mathrm{QCD}} = 8\pi^2f_a F_{a\gamma^*\gamma}(0),
\end{equation}
and $E/N$ is the ratio of the electromagnetic to color anomaly coefficients of the PQ current~\cite{GrillidiCortona:2015jxo,Lu:2020rhp}. We evaluate the fourth component of Eq.~\eqref{eq:tff_physical_orders} for real photons, retaining the leading $1/f_a$ term with $m_a^2\to 0$ in its coefficient, to obtain the QCD coefficient $C_{a\gamma}^{\mathrm{QCD}}$. Table~\ref{tab:axion_photon_orders} gives the cumulative LO, NLO and NNLO results for $C_{a\gamma}^{\mathrm{QCD}}$, using the couplings from Table~\ref{tab:tff_fit_lecs} at all orders. The LO values depend only on the even-parity inputs.

\begin{table}[t]
 \centering
 \caption{Cumulative contributions to the QCD coefficient $C_{a\gamma}^{\mathrm{QCD}}$ for the two NNLO input sets given by Eq.~\eqref{eq:fit_ci_schemes} and the two isospin treatments in Table~\ref{tab:tff_fit_lecs}.}
 \label{tab:axion_photon_orders}
 \setlength{\tabcolsep}{8.5pt}
 \begin{tabular}{lcccc}
 \toprule
 & \multicolumn{2}{c}{Input I (NNLO I)}
 & \multicolumn{2}{c}{Input II (NNLO II)}\\
 \cmidrule(lr){2-3}\cmidrule(lr){4-5}
 Contributions & $\epsilon=0$ & $\epsilon=\epsilon_{\mathrm{phys}}$
 & $\epsilon=0$ & $\epsilon=\epsilon_{\mathrm{phys}}$\\
 \midrule
$\mathrm{LO}$ & $-1.5925$ & $-1.8777$ & $-1.5844$ & $-1.8430$ \\
$\mathrm{LO+NLO}$ & $-1.6501_{-0.0412}^{+0.0412}$ & $-1.9331_{-0.0366}^{+0.0365}$ & $-1.6614_{-0.0443}^{+0.0443}$ & $-1.9236_{-0.0312}^{+0.0311}$ \\
$\mathrm{LO+NLO+NNLO}$ & $-1.6465_{-0.0098}^{+0.0098}$ & $-1.9578_{-0.0138}^{+0.0138}$ & $-1.6465_{-0.0220}^{+0.0220}$ & $-1.9214_{-0.0315}^{+0.0314}$ \\
 \bottomrule
 \end{tabular}
\vspace{0.5cm} 
\end{table}

At NNLO, including the first-order isospin breaking increases the magnitude of $C_{a\gamma}^{\mathrm{QCD}}$ relative to the separately fitted isospin-symmetric solutions by $18.9\%$ and $16.7\%$, respectively. The dominant isospin-breaking shift arises from the LO axion-meson mixing. For the fits including isospin breaking, the NLO corrections are $-0.0554$ and $-0.0806$, and the NNLO corrections are $-0.0247$
and $0.0023$ for inputs I and II, respectively. The small NNLO central shift in input II reflects a delicate cancellation between different contributing terms; its individual profile interval is approximately $0.0023_{-0.0552}^{+0.0553}$. The final physical coefficients differ by about $2\%$ between the two input sets. This is smaller than the relative changes in several individual LECs in Table~\ref{tab:tff_fit_lecs}, indicating that the combination entering the QCD-induced axion amplitude is less sensitive to the two input sets adopted. However, the isospin-breaking enhancement is substantially larger than this spread and is present for both input sets. 

\begin{figure}[t]
 \centering
 \includegraphics[width=0.98\textwidth]{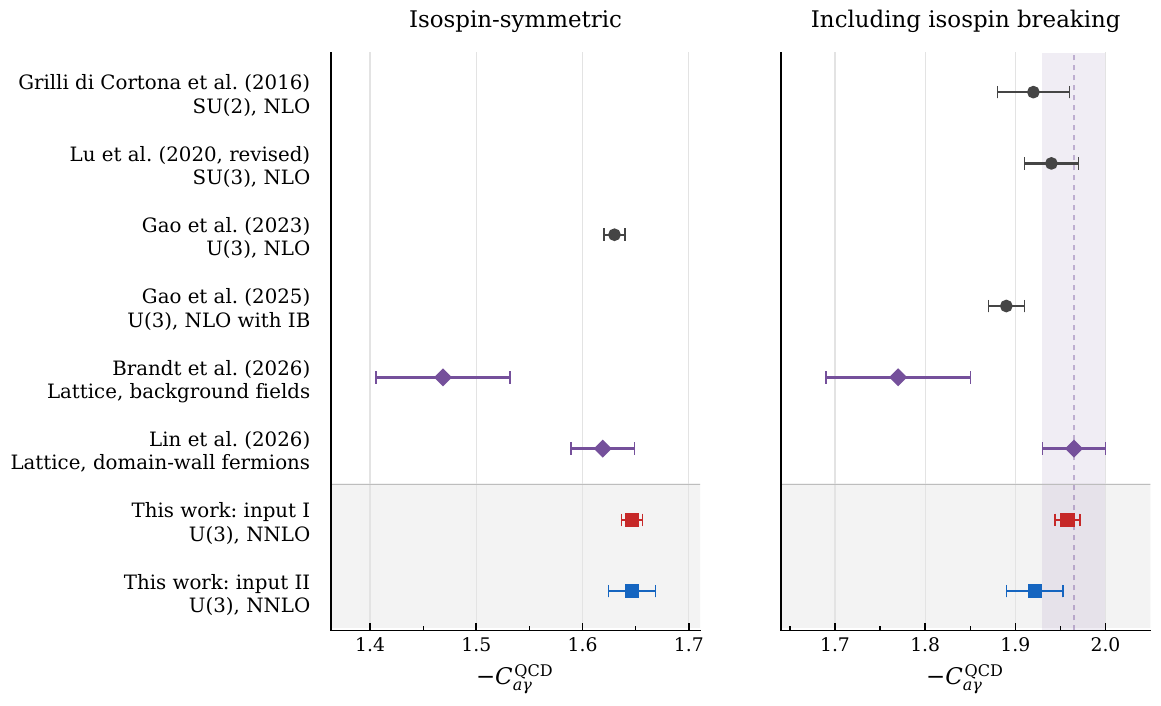}
 \caption{QCD coefficient $-C_{a\gamma}^{\mathrm{QCD}}$ in the isospin-symmetric limit (left) and including the first-order isospin breaking (right). Circles: NLO chiral results~\cite{GrillidiCortona:2015jxo,Lu:2020rhp,Gao:2022xqz,Gao:2024vkw}, with the revised $SU(3)$ value. Diamonds: lattice results~\cite{Brandt:2026wir,Lin:2026axion}. Red (blue) squares: our predictions based on the NNLO input I (II). The vertical band marks the physical result of Ref.~\cite{Lin:2026axion}.}
 \label{fig:axion_photon_comparison}
\end{figure}

We show in Fig.~\ref{fig:axion_photon_comparison} our four NNLO results for the coefficient $-C_{a\gamma}^{\mathrm{QCD}}$, together with their comparisons with other chiral and lattice determinations. In the isospin-symmetric limit, our predictions $C_{a\gamma}^{\mathrm{QCD}} \simeq -1.65$ are close to the $U(3)$ NLO result $-1.63\pm0.01$~\cite{Gao:2022xqz} and the domain-wall lattice result $-1.619\pm0.030$~\cite{Lin:2026axion}. With first-order isospin breaking included, our intervals overlap the $SU(2)$ NLO value $-1.92\pm0.04$~\cite{GrillidiCortona:2015jxo}, the revised $SU(3)$ NLO value $-1.94\pm0.03$~\cite{Lu:2020rhp}, and the domain-wall lattice value $-1.965\pm0.035$~\cite{Lin:2026axion}. However, both central magnitudes exceed the background-field result $1.77\pm0.08$~\cite{Brandt:2026wir}, which incorporates a ChPT estimate of the isospin-breaking correction. Compared with the $U(3)$ NLO analysis with a magnitude of $1.89\pm0.02$~\cite{Gao:2024vkw}, our calculation uses different even-parity inputs and determines the anomalous couplings from the meson TFF data. In particular, the light-quark mass inputs affect the isospin-breaking contribution~\cite{Lin:2026axion}. 

The physical results for the QCD coefficient $C_{a\gamma}^{\mathrm{QCD}}$ are relevant for the PQ models with $E/N\simeq2$, as realized in some Kim-Shifman-Vainshtein-Zakharov constructions~\cite{GrillidiCortona:2015jxo,Kim:1979if,Shifman:1979if}, where the electromagnetic and QCD contributions nearly cancel each other. For $E/N=2$, Eq.~\eqref{eq:axion_photon_coupling} gives $E/N+C_{a\gamma}^{\mathrm{QCD}}=0.0422$ (I) and $0.0786$ (II) at the central values. At the same value of $f_a$, the corresponding total couplings differ by approximately a factor of two, illustrating the sensitivity to the QCD coefficient near the cancellation region. Thus, more precise low-energy meson TFF measurements, together with improved lattice constraints on $\eta-\eta^\prime$ mixing, can further constrain the anomalous amplitudes and sharpen the determination of this suppressed-coupling region.  

\section{Conclusions}
\label{sec:conclusions}

In the framework of large-$N_C$ $U(3)$ ChPT, chiral loops first contribute at NNLO in the combined chiral and $1/N_C$ expansion. They are therefore absent in the NLO analyses of axion-meson mixing and QCD-induced axion-photon coupling~\cite{Gao:2022xqz,Gao:2024vkw}. In the mesonic sector, the NNLO terms have proved important for a simultaneous description of pseudoscalar masses, decay constants, and $\eta-\eta^\prime$ mixing observables~\cite{Guo:2015xva}. We have therefore calculated the corrections to axion-meson mixing and the two-photon decay amplitudes at this order to quantify their effect on the QCD-induced axion-photon coupling.

We derived the NNLO mixing relations for the coupled $\pi^0-\eta_8-\eta_0-a$ system to first order in $m_d-m_u$ and used them to calculate the physical two-photon decay amplitudes, including the one-loop corrections and the local terms specified in Sec.~\ref{sec:tff_amplitudes}. We constrained the relevant even-parity parameters by fitting the pseudoscalar masses, decay constants, and $\eta-\eta^\prime$ mixing observables to the available lattice-QCD data and phenomenological inputs. The two fits, NNLO~I and NNLO~II, assume different ratios among the five $\mathcal{O}(p^6)$ couplings; their common normalization was fitted separately for each set. With the even-parity parameters from each fit kept fixed, we fitted the six odd-intrinsic-parity parameters to the $\pi^0$, $\eta$, and $\eta^\prime$ two-photon data, together with the NDA priors in $U(3)$ ChPT. The two-photon decay widths constrain the magnitudes of the on-shell amplitudes, whereas the normalized singly virtual TFFs probe their momentum dependence.

Combining these fitted amplitudes with the NNLO mixing relations gives the QCD-induced axion-photon coupling. Including the first-order isospin breaking, we obtain
\begin{equation}
 g_{a\gamma\gamma}^{\mathrm{QCD}}
 =\frac{\alpha_{\mathrm{em}}}{2\pi f_a}
 \begin{cases}
-1.9578_{-0.0138}^{+0.0138}, & \mathrm{NNLO\ I},\\[2pt]
 -1.9214_{-0.0315}^{+0.0314}, & \mathrm{NNLO\ II}.
 \end{cases}
 \label{eq:conclusion_axion_photon}
\end{equation}
The coupling magnitudes are $18.9\%$ and $16.7\%$ larger than those obtained in the isospin-symmetric limit, respectively. The uncertainties quoted refer to the single-observable $\Delta\chi^2_{\mathrm{tot}}=1$ profile intervals, with the even-parity inputs fixed and the NDA priors imposed. Both intervals overlap the lattice-QCD calculation with domain-wall fermions~\cite{Lin:2026axion}.

For a PQ model with specified $E/N$ and $f_a$, our result for the QCD coefficient $C_{a\gamma}^{\mathrm{QCD}}$ gives a prediction for the total axion-photon coupling that can be compared with predictions obtained by other methods. The sensitivity to the QCD contribution is particularly obvious at $E/N=2$: while the two central QCD coefficients differ only by about $2\%$, the near cancellation with the electromagnetic contribution makes the central value of the total coupling about twice as large for the NNLO~II as for the NNLO~I input, at the same value of $f_a$. More precise low-energy measurements of the $\eta$ and $\eta^\prime$ TFFs could better constrain the anomalous couplings, while improved lattice-QCD determinations of the $\eta-\eta^\prime$ mixing would sharpen the mixing inputs to the axion amplitude. Beyond the two-photon channel, the NNLO field relations derived can also be used to calculate mixing contributions to other low-energy axion processes.

\begin{acknowledgments}
We thank Sara Collins for providing the lattice data of Ref.~\cite{Bali:2021qem}, and Konstantin Ottnad for clarifying the mixing-angle results of Ref.~\cite{Ottnad:2017bjt} and supplying the corrected ensemble values of $\phi$. This work is supported in part by the National Natural Science Foundation of China under Grant Nos.~12635005, 12475094, and 12135006, the Fundamental Research Funds for the Central Universities under Grant No.~XJ2026000201, as well as the Science and Technology Innovation Leading Talent Support Program of Henan Province under Grant No.~254000510039.
\end{acknowledgments}

\begin{appendices}

\numberwithin{equation}{section}

\section{Higher-order corrections to axion-meson mixing}
\label{app:mixing_corrections}

In this appendix, we detail the higher-order corrections to the axion-meson mixing matrices. The four-derivative, kinetic, and mass corrections are given in the LO basis $\eta_A$ of Eq.~\eqref{eq:etaA}, with the coefficients denoted by $\mathcal{C}_A$, $\mathcal{K}_A$, and $\mathcal{M}_A^2$ before the field redefinition that removes the four-derivative terms. Each coefficient $\delta_k^{X,\mathrm{NLO+NNLO}}$ or $\delta_{m^2}^{X,\mathrm{NLO+NNLO}}$ contains all NLO and NNLO contributions, including the one-loop terms. They are presented as a single combined expression; no separate tree-level or loop coefficients are introduced.

At each chiral order, the expansions in strong isospin breaking and the axion coupling are truncated separately for each coefficient. For the diagonal mesonic and the $\eta-\eta^\prime$ mixing entries, we work in the isospin limit and neglect the axion-induced corrections, which are at least quadratic in $1/f_a$. The $\pi^0-\eta^{(\prime)}$ coefficients are kept to first order in $\epsilon$, the $a-\eta^{(\prime)}$ coefficients to $\mathcal{O}(1/f_a)$, and the $\pi^0-a$ coefficients to  $\mathcal{O}(\epsilon/f_a)$. The diagonal $a-a$ coefficients are computed through their leading nonzero order, $1/f_a^2$, in the isospin limit. Each expression below is understood to the corresponding degree of accuracy, as specified above. We use the abbreviations $c_\theta=\cos\theta$, $s_\theta=\sin\theta$, and introduce
\begin{equation}
	u_\theta=c_\theta-\sqrt2\,s_\theta,
	\qquad
	w_\theta=\sqrt2\,c_\theta+s_\theta.
\end{equation}
It is also convenient to introduce the mass polynomials and isospin-breaking combinations:
\begin{align}
	\mathcal{P}_\eta
	&=\frac{m_\pi^2u_\theta^2+(2m_K^2-m_\pi^2)w_\theta^2}{3},\\[0.15cm]
	\mathcal{P}_{\eta^\prime}
	&=\frac{m_\pi^2w_\theta^2+(2m_K^2-m_\pi^2)u_\theta^2}{3},\\[0.15cm]
	\mathcal{P}_{\eta\eta^\prime}
	&=-\frac{2}{3}(m_K^2-m_\pi^2)u_\theta w_\theta,\\[0.15cm]
	\mathcal{E}_\eta&=\frac{\epsilon}{\sqrt3}\,u_\theta,
	\qquad
	\mathcal{E}_{\eta^\prime}=\frac{\epsilon}{\sqrt3}\,w_\theta.
\end{align}
It should be noted that these polynomials are only algebraic abbreviations, not the LO mass eigenvalues $\bar{m}_\eta^2$ and $\bar{m}_{\eta^\prime}^2$. The higher-order expressions use the renormalized pion and kaon masses $m_\pi, m_K$, while $F_0$ is kept as the decay constant normalization. The products of NLO LECs shown below arise from re-expressing the NLO terms in terms of the renormalized pion and kaon masses.

\subsection{Four-derivative corrections}
\label{app:four_derivative_corrections}

The four-derivative corrections first contribute at NNLO. The ten independent entries of $\mathcal{C}_A$ are given, respectively, as
\begin{align}
	\delta_{\pi^0}^\prime
	&=\frac{32C_{12}}{F_0^2}\,m_\pi^2, \qquad 
    \delta_\eta^\prime
	=\frac{32C_{12}}{F_0^2}\,\mathcal{P}_\eta, \qquad 
	\delta_{\eta^\prime}^\prime
	=\frac{32C_{12}}{F_0^2}\,\mathcal{P}_{\eta^\prime}, \\[0.15cm]
    \delta_a^\prime
	&=\frac{32C_{12}}{F_0^2}
	\left(\mathcal{P}_\eta v_{24}^2+2\mathcal{P}_{\eta\eta^\prime}v_{24}v_{34} 
    +\mathcal{P}_{\eta^\prime}v_{34}^2\right),\\[0.15cm]
	\delta_{\eta\eta^\prime}^\prime
	&=\frac{32C_{12}}{F_0^2}\,\mathcal{P}_{\eta\eta^\prime}, \qquad
	\delta_{\eta\pi^0}^\prime
	=\frac{32C_{12}}{F_0^2}
	\left[\mathcal{E}_\eta+(m_\pi^2-\mathcal{P}_\eta)v_{12}-\mathcal{P}_{\eta\eta^\prime}v_{13}\right],\\
	\delta_{\eta^\prime\pi^0}^\prime
	&=\frac{32C_{12}}{F_0^2}
	\left[\mathcal{E}_{\eta^\prime}+(m_\pi^2-\mathcal{P}_{\eta^\prime})v_{13}
    -\mathcal{P}_{\eta\eta^\prime}v_{12}\right],\\[0.15cm]
	\delta_{a\eta}^\prime
	&=\frac{32C_{12}}{F_0^2}
	\left(\mathcal{P}_\eta v_{24}+\mathcal{P}_{\eta\eta^\prime}v_{34}\right), \qquad
	\delta_{a\eta^\prime}^\prime
	=\frac{32C_{12}}{F_0^2}
	\left(\mathcal{P}_{\eta\eta^\prime}v_{24}+\mathcal{P}_{\eta^\prime}v_{34}\right),\\[0.15cm]
	\delta_{a\pi^0}^\prime
	&=\frac{32C_{12}}{F_0^2}
	\Biggl[m_\pi^2v_{14}
	+\mathcal{E}_\eta v_{24}
	+\mathcal{E}_{\eta^\prime}v_{34}
	+\left(\frac{m_\pi^2}{2}-\mathcal{P}_\eta\right)v_{12}v_{24}
	-\mathcal{P}_{\eta\eta^\prime}(v_{12}v_{34}+v_{13}v_{24})
	\nonumber\\*
	&\hspace{15mm}
    +\left(\frac{m_\pi^2}{2}-\mathcal{P}_{\eta^\prime}\right)v_{13}v_{34}\Biggr].
\end{align}
In particular, the products $v_{12}v_{24}$ and $v_{13}v_{34}$ are present in $\delta_{a\pi^0}^\prime$, and the quadratic axion-mixing terms in $\delta_a^\prime$.

\subsection{Kinetic corrections through NNLO}
\label{app:kinetic_through_NNLO}

The following expressions combine the NLO and NNLO terms, the products of the NLO LECs generated by the chosen mass convention, as well as the one-loop contributions. We use the finite loop function
\begin{equation}
	A_0(m^2)=-m^2\log\frac{m^2}{\mu^2}.
	\label{eq:app_A0}
\end{equation}
For compactness, the four purely mesonic coefficients are denoted by
\begin{align}
	\kappa_\pi&\equiv\delta_k^{\pi,\mathrm{NLO+NNLO}},
	&\kappa_\eta&\equiv\delta_k^{\eta\eta,\mathrm{NLO+NNLO}},
	\nonumber\\[0.15cm]
	\kappa_{\eta^\prime}&\equiv\delta_k^{\eta^\prime\eta^\prime,\mathrm{NLO+NNLO}},
	&\kappa_{\eta\eta^\prime}&\equiv
	\delta_k^{\eta\eta^\prime,\mathrm{NLO+NNLO}}.
\end{align}
Thus, each $\kappa$ below includes both chiral orders and its loop contribution, and their explicit expressions are given, respectively, as
\begin{align}
	\kappa_\pi
	={}&\frac{8L_5m_\pi^2}{F_0^2}
	+\frac{8L_4}{F_0^2}(2m_K^2+m_\pi^2)
	+\frac{64L_5(L_5-2L_8)}{F_0^4}m_\pi^4+\frac{16(C_{14}+C_{17})}{F_0^2}m_\pi^4
	\nonumber\\[0.10cm]
	& +\frac{2A_0(m_\pi^2)+A_0(m_K^2)}{48\pi^2F_0^2},\\[0.15cm]
	\kappa_\eta
	={}&\frac{8L_5}{F_0^2}\mathcal{P}_\eta+\Lambda_1s_\theta^2
	+\frac{8L_4}{F_0^2}(2m_K^2+m_\pi^2)+\frac{64L_5(L_5-2L_8)}{3F_0^4}
	\left[m_\pi^4u_\theta^2
	+(2m_K^4-m_\pi^4)w_\theta^2\right]
	\nonumber\\[0.10cm]
	&+\frac{16(C_{14}+C_{17})}{3F_0^2}
	\left[m_\pi^4u_\theta^2+(2m_K^2-m_\pi^2)^2w_\theta^2\right]
	\nonumber\\[0.10cm]
	&+\frac{8L_{18}}{F_0^2}s_\theta
	\left[(2m_K^2+m_\pi^2)s_\theta
	+2\sqrt2(m_K^2-m_\pi^2)c_\theta\right]
	+\frac{c_\theta^2 A_0(m_K^2)}{16\pi^2F_0^2},\\[0.15cm]
	\kappa_{\eta^\prime}
	={}&\frac{8L_5}{F_0^2}\mathcal{P}_{\eta^\prime}+\Lambda_1c_\theta^2
	+\frac{8L_4}{F_0^2}(2m_K^2+m_\pi^2)+\frac{64L_5(L_5-2L_8)}{3F_0^4}
	\left[m_\pi^4w_\theta^2+(2m_K^4-m_\pi^4)u_\theta^2\right]
	\nonumber\\[0.10cm]
	&+\frac{16(C_{14}+C_{17})}{3F_0^2}
	\left[m_\pi^4w_\theta^2+(2m_K^2-m_\pi^2)^2u_\theta^2\right]
	\nonumber\\[0.10cm]
	&+\frac{8L_{18}}{F_0^2}c_\theta
	\left[(2m_K^2+m_\pi^2)c_\theta-2\sqrt2(m_K^2-m_\pi^2)s_\theta\right]+\frac{s_\theta^2 A_0(m_K^2)}{16\pi^2F_0^2},\\[0.15cm]
	\kappa_{\eta\eta^\prime}
	={}&\frac{8L_5}{F_0^2}\mathcal{P}_{\eta\eta^\prime}-\Lambda_1s_\theta c_\theta-\frac{128L_5(L_5-2L_8)}{3F_0^4}(m_K^4-m_\pi^4)u_\theta w_\theta
	\nonumber\\[0.10cm]
	&-\frac{64(C_{14}+C_{17})}{3F_0^2}m_K^2(m_K^2-m_\pi^2)u_\theta w_\theta
	\nonumber\\[0.10cm]
	&-\frac{8L_{18}}{F_0^2}\left[\sqrt2(m_K^2-m_\pi^2)(c_\theta^2-s_\theta^2)
	+(2m_K^2+m_\pi^2)c_\theta s_\theta\right]
	+\frac{c_\theta s_\theta A_0(m_K^2)}{16\pi^2F_0^2}.
\end{align}
The remaining coefficients can be expressed in terms of these purely mesonic coefficients and the following combinations:
\begin{align}
	\mathcal{B}_\eta
	&=\left[\frac{8L_5}{F_0^2}+\frac{32(C_{14}+C_{17})m_\pi^2}{F_0^2}\right]
	\mathcal{E}_\eta-\frac{4\sqrt6\,\epsilon L_{18}}{F_0^2}s_\theta,\\[0.15cm]
	\mathcal{B}_{\eta^\prime}
	&=\left[\frac{8L_5}{F_0^2}+\frac{32(C_{14}+C_{17})m_\pi^2}{F_0^2}\right]
	\mathcal{E}_{\eta^\prime}+\frac{4\sqrt6\,\epsilon L_{18}}{F_0^2}c_\theta,\\[0.15cm]
	\mathcal{S}_\pi
	&=-\frac{4\epsilon(L_{46}+L_{53})}{F_0f_a},\\[0.15cm]
	\mathcal{S}_\eta
	&=-\frac{F_0\Lambda_1}{\sqrt6\,f_a}s_\theta+\frac{4(L_{46}+L_{53})}{\sqrt6\,F_0f_a}
	\left[(2m_K^2+m_\pi^2)s_\theta+2\sqrt2(m_K^2-m_\pi^2)c_\theta\right],\\[0.15cm]
	\mathcal{S}_{\eta^\prime}
	&=\frac{F_0\Lambda_1}{\sqrt6\,f_a}c_\theta-\frac{4(L_{46}+L_{53})}{\sqrt6\,F_0f_a}
	\left[(2m_K^2+m_\pi^2)c_\theta-2\sqrt2(m_K^2-m_\pi^2)s_\theta\right],\\[0.15cm]
	\mathcal{S}_a
	&=\frac{F_0^2\Lambda_1}{6f_a^2},
\end{align}
where $\mathcal{B}_\eta$, $\mathcal{B}_{\eta^\prime}$, $\mathcal{S}_\eta$, and $\mathcal{S}_{\eta^\prime}$ combine the relevant NLO and NNLO contributions; they do not introduce additional independent parameters.

The other six independent entries of $\mathcal{K}_A$ are given, respectively, as
\begin{align}
	\delta_k^{\pi^0\eta,\mathrm{NLO+NNLO}}
	&=\mathcal{B}_\eta+(\kappa_\pi-\kappa_\eta)v_{12}-\kappa_{\eta\eta^\prime}v_{13},\\[0.15cm]
	\delta_k^{\pi^0\eta^\prime,\mathrm{NLO+NNLO}}
	&=\mathcal{B}_{\eta^\prime}+(\kappa_\pi-\kappa_{\eta^\prime})v_{13}-\kappa_{\eta\eta^\prime}v_{12},\\[0.15cm]
	\delta_k^{\eta a,\mathrm{NLO+NNLO}}
	&=\kappa_\eta v_{24}+\kappa_{\eta\eta^\prime}v_{34}+\mathcal{S}_\eta,\\[0.15cm]
	\delta_k^{\eta^\prime a,\mathrm{NLO+NNLO}}
	&=\kappa_{\eta\eta^\prime}v_{24}+\kappa_{\eta^\prime}v_{34}+\mathcal{S}_{\eta^\prime},\\[0.15cm]
	\delta_k^{\pi^0a,\mathrm{NLO+NNLO}}
	&={}\kappa_\pi v_{14}+\mathcal{B}_\eta v_{24}+\mathcal{B}_{\eta^\prime}v_{34}+\left(\frac{\kappa_\pi}{2}-\kappa_\eta\right)v_{12}v_{24}-\kappa_{\eta\eta^\prime}(v_{12}v_{34}+v_{13}v_{24})
	\nonumber\\[0.10cm]
	&\quad +\left(\frac{\kappa_\pi}{2}-\kappa_{\eta^\prime}\right)v_{13}v_{34}-v_{12}\mathcal{S}_\eta-v_{13}\mathcal{S}_{\eta^\prime}+\mathcal{S}_\pi,\\[0.15cm]
	\delta_k^{aa,\mathrm{NLO+NNLO}}
	&={}\kappa_\eta v_{24}^2+2\kappa_{\eta\eta^\prime}v_{24}v_{34}+\kappa_{\eta^\prime}v_{34}^2+2v_{24}\mathcal{S}_\eta+2v_{34}\mathcal{S}_{\eta^\prime}+\mathcal{S}_a.
\end{align}

\subsection{Mass corrections through NNLO}
\label{app:mass_through_NNLO}

The mass corrections are defined before kinetic normalization, with
\begin{equation}
	(\mathcal{M}_A^2)_{ij}=\bar{m}_i^2\delta_{ij}+\delta_{m^2}^{ij,\mathrm{NLO+NNLO}}.
\end{equation}
The diagonal notation used here is $\pi$, $\eta$, $\eta^\prime$, and $aa$, as in the main text. The expressions combine the NLO and NNLO local contributions, as well as the one-loop terms; no separate loop matrix is added to them.

For $n=1,2,3$, we define
\begin{align}
	\mathcal{Q}_\eta^{(n)}&=\frac{m_\pi^{2n} u_\theta^2+(2m_K^2-m_\pi^2)^n w_\theta^2}{3},\\[0.15cm]
	\mathcal{Q}_{\eta^\prime}^{(n)}&=\frac{m_\pi^{2n} w_\theta^2+(2m_K^2-m_\pi^2)^n u_\theta^2}{3},\\[0.15cm]
	\mathcal{Q}_{\eta\eta^\prime}^{(n)}&=\frac{(m_\pi^{2n}-(2m_K^2-m_\pi^2)^n)u_\theta w_\theta}{3},
\end{align}
and
\begin{align}
	\mathcal{W}_\eta&=\frac{m_\pi^6u_\theta^2+(2m_K^2-m_\pi^2)(2m_K^4-m_\pi^4)w_\theta^2}{3},\nonumber\\[0.15cm]
	\mathcal{W}_{\eta^\prime}&=\frac{m_\pi^6w_\theta^2+(2m_K^2-m_\pi^2)(2m_K^4-m_\pi^4)u_\theta^2}{3},\\[0.15cm]
	\mathcal{W}_{\eta\eta^\prime}&=\frac{[m_\pi^6-(2m_K^2-m_\pi^2)(2m_K^4-m_\pi^4)]u_\theta w_\theta}{3}.
\end{align}
We also introduce the following mass-dependent combinations:
\begin{align}
	\mathcal{T}_\eta^{(n)}
	&=2\sqrt2(m_K^{2n}-m_\pi^{2n})c_\theta+(2m_K^{2n}+m_\pi^{2n})s_\theta,\qquad n=1,2,\\[0.15cm]
	\mathcal{T}_{\eta^\prime}^{(n)}
	&=(2m_K^{2n}+m_\pi^{2n})c_\theta-2\sqrt2(m_K^{2n}-m_\pi^{2n})s_\theta,\qquad n=1,2,\\[0.15cm]
	\mathcal{H}_\eta
	&=4\sqrt2m_K^2(m_K^2-m_\pi^2)c_\theta+(4m_K^4-4m_K^2m_\pi^2+3m_\pi^4)s_\theta,\\[0.15cm]
	\mathcal{H}_{\eta^\prime}
	&=(4m_K^4-4m_K^2m_\pi^2+3m_\pi^4)c_\theta-4\sqrt2m_K^2(m_K^2-m_\pi^2)s_\theta.
\end{align}
In the loop functions, $m_\pi$ and $m_K$ denote the renormalized masses, whereas $\bar{m}_\eta$ and $\bar{m}_{\eta^\prime}$ are the LO mass eigenvalues. A common kaon mass is used in the loop functions, and the contributions induced by the strong charged-neutral kaon mass splitting are neglected. The local terms retain the mass re-expression convention stated above. The loop combinations are abbreviated as
\begin{align}
	\mathcal{A}_\ell&=u_\theta^2 A_0(\bar{m}_\eta^2)+w_\theta^2 A_0(\bar{m}_{\eta^\prime}^2), \qquad
	\mathcal{A}_s =w_\theta^2 A_0(\bar{m}_\eta^2)+u_\theta^2 A_0(\bar{m}_{\eta^\prime}^2),
	\label{eq:app_mass_loop_combinations}\\[0.15cm]
	\mathcal{D}_\pi&=u_\theta v_{12}\bigl[A_0(\bar{m}_\eta^2)-A_0(m_\pi^2)\bigr]
	+w_\theta v_{13}\bigl[A_0(\bar{m}_{\eta^\prime}^2)-A_0(m_\pi^2)\bigr].
\end{align}
It is noted that $\mathcal{D}_\pi\sim\mathcal{O}(\epsilon)$ because $v_{12}$ and $v_{13}$ already contain one power of isospin breaking.

Writing the four purely mesonic corrections as
\begin{align}
	\rho_\pi&=\delta_{m^2}^{\pi,\mathrm{NLO+NNLO}},&
	\rho_\eta&=\delta_{m^2}^{\eta,\mathrm{NLO+NNLO}},\nonumber\\[0.15cm]
	\rho_{\eta^\prime}&=\delta_{m^2}^{\eta^\prime,\mathrm{NLO+NNLO}},&
	\rho_{\eta\eta^\prime}&=\delta_{m^2}^{\eta\eta^\prime,\mathrm{NLO+NNLO}}, 
\end{align}
we have 
\begin{align}
	\rho_\pi={}&\frac{16L_8m_\pi^4}{F_0^2}
	+\frac{16L_6m_\pi^2(2m_K^2+m_\pi^2)}{F_0^2}
    +\frac{256L_8(L_5-2L_8)m_\pi^6}{F_0^4}
	+\frac{16(3C_{19}+2C_{31})m_\pi^6}{F_0^2}
	\nonumber\\[0.10cm]
	&+\frac{m_\pi^2}{96\pi^2F_0^2}\left[A_0(m_\pi^2)+2A_0(m_K^2)+\mathcal{A}_\ell\right],
	\label{eq:app_mass_rhopi}\\[0.25cm]
	\rho_\eta={}&
	\frac{16L_8}{F_0^2}\mathcal{Q}_\eta^{(2)}
	+\frac23\Lambda_2s_\theta\mathcal{T}_\eta^{(1)}
	+\frac{16L_6(2m_K^2+m_\pi^2)}{F_0^2}\mathcal{Q}_\eta^{(1)}
	+\frac{16L_7}{3F_0^2}(\mathcal{T}_\eta^{(1)})^2
    -\frac{16L_{25}s_\theta}{F_0^2}\mathcal{H}_\eta
	\nonumber\\[0.10cm]
	&+6\left(2m_K^2+m_\pi^2\right) s_\theta^2v_2^{(2)}
	+\frac{256L_8(L_5-2L_8)}{F_0^4}\mathcal{W}_\eta
    +\frac{16(L_5-2L_8)\Lambda_2s_\theta}{3F_0^2}\mathcal{T}_\eta^{(2)}
	\nonumber\\[0.10cm]
	&+\frac{16(3C_{19}+2C_{31})}{F_0^2}\mathcal{Q}_\eta^{(3)}
    +\frac{1}{288\pi^2F_0^2}\biggl\{
	m_\pi^2u_\theta^2\left[\mathcal{A}_\ell+9A_0(m_\pi^2)\right]
	+2\left(2m_K^2-m_\pi^2\right)w_\theta^2\mathcal{A}_s
	\nonumber\\[0.10cm]
	&\qquad+6\left[-m_\pi^2c_\theta^2
	+2\sqrt2(2m_K^2-m_\pi^2)c_\theta s_\theta
	+4m_K^2s_\theta^2\right]A_0(m_K^2)\biggr\},\\[0.25cm]
	\rho_{\eta^\prime}={}&
	\frac{16L_8}{F_0^2}\mathcal{Q}_{\eta^\prime}^{(2)}
	+\frac23\Lambda_2c_\theta\mathcal{T}_{\eta^\prime}^{(1)}
	+\frac{16L_6(2m_K^2+m_\pi^2)}{F_0^2}\mathcal{Q}_{\eta^\prime}^{(1)}
	+\frac{16L_7}{3F_0^2}(\mathcal{T}_{\eta^\prime}^{(1)})^2
	-\frac{16L_{25}c_\theta}{F_0^2}\mathcal{H}_{\eta^\prime}
    \nonumber\\[0.10cm]
	&+6\left(2m_K^2+m_\pi^2\right) c_\theta^2v_2^{(2)}
	+\frac{256L_8(L_5-2L_8)}{F_0^4}\mathcal{W}_{\eta^\prime}
    +\frac{16(L_5-2L_8)\Lambda_2c_\theta}{3F_0^2}\mathcal{T}_{\eta^\prime}^{(2)}
	\nonumber\\[0.10cm]
	&+\frac{16(3C_{19}+2C_{31})}{F_0^2}\mathcal{Q}_{\eta^\prime}^{(3)}
    +\frac{1}{288\pi^2F_0^2}\biggl\{
	m_\pi^2w_\theta^2 \left[\mathcal{A}_\ell+9A_0(m_\pi^2)\right]
	+2\left(2m_K^2-m_\pi^2\right) u_\theta^2\mathcal{A}_s
	\nonumber\\[0.10cm]
	&\qquad+6\left[4m_K^2c_\theta^2
	-2\sqrt2 \left(2m_K^2-m_\pi^2\right) c_\theta s_\theta
	-m_\pi^2s_\theta^2\right] A_0(m_K^2)\biggr\},\\[0.25cm]
	\rho_{\eta\eta^\prime}={}&
	\frac{16L_8}{F_0^2}\mathcal{Q}_{\eta\eta^\prime}^{(2)}
	-\frac{\Lambda_2}{3}
	\left(c_\theta\mathcal{T}_\eta^{(1)}+s_\theta\mathcal{T}_{\eta^\prime}^{(1)}\right)
	+\frac{16L_6(2m_K^2+m_\pi^2)}{F_0^2}\mathcal{Q}_{\eta\eta^\prime}^{(1)}
    -\frac{16L_7}{3F_0^2}\mathcal{T}_\eta^{(1)}\mathcal{T}_{\eta^\prime}^{(1)}
	\nonumber\\[0.10cm]
	&+\frac{8L_{25}}{F_0^2} \left(c_\theta\mathcal{H}_\eta+s_\theta\mathcal{H}_{\eta^\prime}\right)
    +\frac{256L_8(L_5-2L_8)}{F_0^4}\mathcal{W}_{\eta\eta^\prime}
	-6\left(2m_K^2+m_\pi^2\right) c_\theta s_\theta v_2^{(2)}
	\nonumber\\[0.10cm]
	&-\frac{8(L_5-2L_8)\Lambda_2}{3F_0^2}
	\left(c_\theta\mathcal{T}_\eta^{(2)}+s_\theta\mathcal{T}_{\eta^\prime}^{(2)}\right)
    +\frac{16(3C_{19}+2C_{31})}{F_0^2}\mathcal{Q}_{\eta\eta^\prime}^{(3)}
	\nonumber\\[0.10cm]
	&+\frac{1}{288\pi^2F_0^2}\biggl\{
	u_\theta w_\theta\left[m_\pi^2 \left(\mathcal{A}_\ell+9A_0(m_\pi^2)\right)
	-2\left(2m_K^2-m_\pi^2\right)\mathcal{A}_s\right]
	\nonumber\\[0.10cm]
	&\qquad-6\left[\sqrt2 \left(2m_K^2-m_\pi^2\right)\left(c_\theta^2-s_\theta^2\right)
	+\left(4m_K^2+m_\pi^2\right) c_\theta s_\theta\right] A_0(m_K^2)\biggr\}.
\end{align}

The isospin-breaking combinations needed in the remaining entries read
\begin{align}
	\mathcal{I}_\eta={}&
	\left[\frac{32L_8m_\pi^2+16L_6(2m_K^2+m_\pi^2)+48(3C_{19}+2C_{31})m_\pi^4}{F_0^2}
	+\frac{256L_8(L_5-2L_8)m_\pi^4}{F_0^4}\right]\mathcal{E}_\eta
	\nonumber\\[0.10cm]
	&-\frac{\sqrt6}{3}\Lambda_2\epsilon s_\theta
	-\frac{16\sqrt6L_7\epsilon}{3F_0^2}\mathcal{T}_\eta^{(1)}
	+\frac{16\sqrt6L_{25}\epsilon m_\pi^2 s_\theta}{F_0^2}
	\nonumber\\[0.10cm]
	&+\frac{\epsilon}{96\sqrt3\pi^2F_0^2}
	\Bigl[u_\theta(\mathcal{A}_\ell+5A_0(m_\pi^2))+(c_\theta-4\sqrt2s_\theta)A_0(m_K^2)\Bigr]
	+\frac{m_\pi^2 u_\theta}{48\pi^2F_0^2}\mathcal{D}_\pi,\\[0.50cm]
	\mathcal{I}_{\eta^\prime}={}&
	\left[\frac{32L_8m_\pi^2+16L_6(2m_K^2+m_\pi^2)+48(3C_{19}+2C_{31})m_\pi^4}{F_0^2}
	+\frac{256L_8(L_5-2L_8)m_\pi^4}{F_0^4}\right]\mathcal{E}_{\eta^\prime}
	\nonumber\\[0.10cm]
	&+\frac{\sqrt6}{3}\Lambda_2\epsilon c_\theta
	+\frac{16\sqrt6L_7\epsilon}{3F_0^2}\mathcal{T}_{\eta^\prime}^{(1)}
	-\frac{16\sqrt6L_{25}\epsilon m_\pi^2 c_\theta}{F_0^2}
	\nonumber\\[0.10cm]
	&+\frac{\epsilon}{96\sqrt3\pi^2F_0^2}
	\Bigl[w_\theta(\mathcal{A}_\ell+5A_0(m_\pi^2))+(4\sqrt2c_\theta+s_\theta)A_0(m_K^2)\Bigr]
	+\frac{m_\pi^2 w_\theta}{48\pi^2F_0^2}\mathcal{D}_\pi.
\end{align}
The terms proportional to $\mathcal{D}_\pi$ are already linear in the isospin breaking, and hence no additional factor of $\epsilon$ is implied.

The direct axion combinations read
\begin{align}
	\mathcal{J}_\pi={}&\frac{F_0\epsilon\Lambda_2}{3f_a}
	-\frac{16L_{25}\epsilon m_\pi^2}{F_0f_a},\\[0.15cm]
	\mathcal{J}_\eta={}&-\frac{F_0\Lambda_2}{3\sqrt6f_a}\mathcal{T}_\eta^{(1)}
	-\frac{\sqrt6F_0(2m_K^2+m_\pi^2)s_\theta}{f_a}v_2^{(2)}
    +\frac{4\sqrt6L_{25}}{3F_0f_a}\mathcal{H}_\eta
    -\frac{4\sqrt6(L_5-2L_8)\Lambda_2}{9F_0f_a}\mathcal{T}_\eta^{(2)},\\
	\mathcal{J}_{\eta^\prime}={}&\frac{F_0\Lambda_2}{3\sqrt6f_a}\mathcal{T}_{\eta^\prime}^{(1)}
	+\frac{\sqrt6F_0(2m_K^2+m_\pi^2)c_\theta}{f_a}v_2^{(2)}
    -\frac{4\sqrt6L_{25}}{3F_0f_a}\mathcal{H}_{\eta^\prime}
	+\frac{4\sqrt6(L_5-2L_8)\Lambda_2}{9F_0f_a}\mathcal{T}_{\eta^\prime}^{(2)},\\
	\mathcal{J}_a={}&\frac{F_0^2(2m_K^2+m_\pi^2)}{f_a^2}v_2^{(2)}.
\end{align}
Using these combinations, the six remaining independent mass corrections are given, respectively, as
\begin{align}
	\delta_{m^2}^{\pi\eta,\mathrm{NLO+NNLO}}
	&=\mathcal{I}_\eta+(\rho_\pi-\rho_\eta)v_{12}
	-\rho_{\eta\eta^\prime}v_{13},\\[0.15cm]
	\delta_{m^2}^{\pi\eta^\prime,\mathrm{NLO+NNLO}}
	&=\mathcal{I}_{\eta^\prime}+(\rho_\pi-\rho_{\eta^\prime})v_{13}
	-\rho_{\eta\eta^\prime}v_{12},\\[0.15cm]
	\delta_{m^2}^{\eta a,\mathrm{NLO+NNLO}}
	&=\rho_\eta v_{24}+\rho_{\eta\eta^\prime}v_{34}+\mathcal{J}_\eta,\\[0.15cm]
	\delta_{m^2}^{\eta^\prime a,\mathrm{NLO+NNLO}}
	&=\rho_{\eta\eta^\prime}v_{24}+\rho_{\eta^\prime}v_{34}+\mathcal{J}_{\eta^\prime},\\[0.15cm]
	\delta_{m^2}^{\pi a,\mathrm{NLO+NNLO}}
	&={}\rho_\pi v_{14}+\mathcal{I}_\eta v_{24}+\mathcal{I}_{\eta^\prime}v_{34}
	+\left(\frac{\rho_\pi}{2}-\rho_\eta\right)v_{12}v_{24}
    -\rho_{\eta\eta^\prime}(v_{12}v_{34}+v_{13}v_{24})
	\nonumber \\[0.15cm]
    & \quad +\left(\frac{\rho_\pi}{2}-\rho_{\eta^\prime}\right)v_{13}v_{34}
    -v_{12}\mathcal{J}_\eta-v_{13}\mathcal{J}_{\eta^\prime}
	+\mathcal{J}_\pi,\\[0.15cm]
	\delta_{m^2}^{aa,\mathrm{NLO+NNLO}}
	&=\rho_\eta v_{24}^2+2\rho_{\eta\eta^\prime}v_{24}v_{34}+\rho_{\eta^\prime}v_{34}^2+2v_{24}\mathcal{J}_\eta+2v_{34}\mathcal{J}_{\eta^\prime}+\mathcal{J}_a.
\end{align}

Finally, the pure $\eta-\eta^\prime$ four-derivative, kinetic, and mass coefficients reproduce Eqs.~(A.1)--(A.9) of Ref.~\cite{Guo:2015xva} through NNLO, with the same mass and decay constant conventions. 

\end{appendices}

\bibliography{reference}

\end{document}